\documentclass[11pt,letterpaper]{article}
\usepackage[T1]{fontenc}
\usepackage[utf8]{inputenc}
\usepackage{lmodern}
\usepackage[margin=1in]{geometry}
\usepackage{amsmath,amssymb,amsthm,mathtools,bm}
\usepackage{booktabs,microtype,needspace}
\usepackage[authoryear,round]{natbib}
\usepackage{xcolor}

\usepackage[hidelinks,pagebackref,bookmarksnumbered=true]{hyperref}
\renewcommand*{\backrefalt}[4]{%
  {\small\ifcase#1\or Cited on p.~#2.\else Cited on pp.~#2.\fi}}
\hypersetup{pdftitle={Contingent Reasoning and the Design of Simple Auctions},pdfauthor={Masaki Miyashita, Yuta Nakamura, Noriaki Okamoto},pdfsubject={Contingent reasoning, multi-unit auctions, and payoff non-bossiness}}
\newcommand{\bs}{\boldsymbol{s}}
\newcommand{\XP}{{\bf XP}}
\newcommand{\OXP}{{\bf OXP}}
\newcommand{\SP}{{\bf SP}}
\newcommand{\OSP}{{\bf OSP}}
\newcommand{\0}{\boldsymbol{0}}

\newcommand{\R}{\mathbb{R}}
\newcommand{\Z}{\mathbb{Z}}
\newcommand{\calG}{\mathcal{G}}
\newcommand{\calI}{\mathcal{I}}
\newcommand{\calN}{\mathcal{N}}
\newcommand{\calT}{\mathcal{T}}
\newcommand{\Path}{\text{\rm Path\hspace{1pt}}}
\newenvironment{withproof}[1]{\def\resultproof{#1}}{}
\newcommand{\resultheading}[1]{%
  \ifdefined\resultproof\hyperref[\resultproof]{#1}\else#1\fi}
\newtheoremstyle{linkedresult}{\topsep}{\topsep}{\itshape}{}{\bfseries}{.}{.5em}
  {\resultheading{\thmname{#1}\thmnumber{ #2}}\thmnote{ \normalfont(#3)}}
\theoremstyle{linkedresult}
\newtheorem{proposition}{Proposition}
\newtheorem{corollary}{Corollary}

\newtheorem{lemma}{Lemma}

\theoremstyle{definition}
\newtheorem{definition}{Definition}
\newtheorem{example}{Example}
\theoremstyle{remark}

\title{Contingent Reasoning and the Design of Simple Auctions\thanks{Miyashita and Nakamura wrote earlier versions of this paper under the title ``The Measurement of Obviousness'' and presented an early version at the Summer Workshop 2018 Fukuoka (Fukuoka University, August 2018); we thank the participants for their helpful comments. The earlier versions already contained the measure studied here. Miyashita and Nakamura originally studied the most obvious auction in a model of heterogeneous goods with additive valuations, and they added initial results on the Ausubel auction around 2021. In 2026, Okamoto led the work that strengthened the results on the Ausubel auction, in particular the analysis of tie-breaking rules, which resulted in the present version.\endgraf Nakamura acknowledges financial support from JSPS KAKENHI Grant Number JP24K16334, and Okamoto acknowledges financial support from JSPS KAKENHI Grant Number JP24K16338.}}
\author{Masaki Miyashita\thanks{HKU Business School, The University of Hong Kong, Hong Kong; \href{mailto:masaki11@hku.hk}{masaki11@hku.hk}.}
\and Yuta Nakamura\thanks{School of Economics and Business Administration, Yokohama City University, Yokohama 236-0027, Japan; \href{mailto:y_naka@yokohama-cu.ac.jp}{\nolinkurl{y_naka@yokohama-cu.ac.jp}}.}
\and Noriaki Okamoto\thanks{Department of Economics, Meiji Gakuin University, Tokyo 108-8636, Japan; \href{mailto:nokamoto@eco.meijigakuin.ac.jp}{nokamoto@eco.meijigakuin.ac.jp}.}}
\date{November 9, 2026}
\makeatletter
\newcommand*{\RecordEquationUse}[1]{\global\@namedef{eqcited@#1}{}}
\newcommand*{\EquationReturn}[1]{%
  \ifcsname eqcited@\df@label\endcsname
    \hyperlink{eq-use.\df@label}{#1}%
  \else #1\fi}
\newtagform{linked-equations}[\EquationReturn]{(}{)}
\usetagform{linked-equations}
\let\ordinaryeqref\eqref
\DeclareRobustCommand{\linkedeqref}[1]{%
  \ifmeasuring@\else
    \ifcsname eqmarked@#1\endcsname\else
      \global\@namedef{eqmarked@#1}{}%
      \Hy@raisedlink{\hypertarget{eq-use.#1}{}}%
      \protected@write\@auxout{}{\string\RecordEquationUse{#1}}%
    \fi
  \fi
  {\let\df@label\@empty\ordinaryeqref{#1}}}
\let\eqref\linkedeqref
\makeatother
\begin{document}
\maketitle
\begin{abstract}
We extend \citeauthor{Li2017OXP}'s (\citeyear{Li2017OXP}) obvious ex-post equilibrium by allowing an agent to partition the possible profiles of opponents' types into cases when verifying a prescribed strategy. Our measure counts how many cases are needed to show that, within each case, the worst payoff from following the strategy is at least as high as the best payoff from deviating. We compare a sealed-bid Vickrey auction with two Ausubel auctions that implement the same Vickrey rule. The measure is highest under sealed bidding, strictly lower in the Ausubel auction that reveals only whether bidding continues, and lower still in the Ausubel auction that also reveals past aggregate demand. We characterize the minimum over all ex-post implementations of a Vickrey rule and construct an auction that attains it. Under payoff non-bossiness, an Ausubel auction with aggregate-demand feedback attains the constrained minimum. We also extend the measure to dominant-strategy implementation.
\end{abstract}

\clearpage
\section{Introduction}\label{sec:introduction}
In the mechanism design literature, implementation in a stronger solution concept is often regarded as more likely to achieve outcomes close to theoretical predictions. In particular, dominant-strategy implementation has an important advantage: an agent's prescribed behavior is optimal regardless of the other agents' behavior. Experimental evidence nevertheless suggests that the extensive game form can help agents understand their incentives even when the associated solution concept is weaker.

\citet{KagelLevin2009} make this tension particularly clear. They compare static Vickrey auctions \citep{Vickrey1961} with two ascending Ausubel formats \citep{Ausubel2004}, one with feedback during bidding and one without. Sincere bidding is dominant in the static and no-feedback formats, but generally not in the feedback format. Nevertheless, feedback produces behavior closer to sincere bidding, especially initially. The relevant distinction is therefore not simply between static and dynamic mechanisms. What information does an ascending auction need to disclose to simplify incentive reasoning, and how does this benefit relate to the strength of its solution concept?

This paper addresses these questions by measuring the contingent comparisons needed to verify prescribed behavior. We compare three ways to implement the same Vickrey rule. The sealed-bid Vickrey auction requires the most cases. The Ausubel auction that reveals only whether bidding continues requires strictly fewer, and the Ausubel auction that also reveals past aggregate demand requires fewer still. We then ask whether the latter Ausubel auction is the simplest implementation and show that it plays an important role under payoff non-bossiness.

The theory of obvious strategy-proofness provides a way to study this distinction between the strength of incentives and the ease of understanding them. A strategy is obviously dominant if, at an earliest information set where it differs from a deviation, its worst possible outcome is no worse than the deviation's best possible outcome \citep{Li2017OSP}. Obvious ex-post equilibrium applies the same comparison when uncertainty concerns opponents' types and those opponents follow their prescribed type-strategies \citep{Li2017OXP}. These concepts explain why an ascending format can simplify incentives in a single-object auction. For multiple objects, however, the Ausubel and Vickrey auctions both fail obvious strategy-proofness and the obvious ex-post criterion on the domain considered here. A binary distinction between obvious and nonobvious mechanisms therefore does not rank these two formats.

In this paper, we weaken the notion of obvious ex-post equilibrium by allowing a finite number of contingent comparisons. Given a prescribed strategy and a deviation, divide the opponents' compatible type profiles into events. On each event, require the worst payoff from the prescribed strategy to be no lower than the best payoff from the deviation. This guarantees that every prescribed payoff in the event is at least as high as every deviation payoff in the event, even if the two payoffs arise under different opponents' type profiles. The agent therefore need not match the two strategies' payoffs at each individual type profile to verify optimality within that event. We say that a type-strategy profile is an \emph{$N$-framing ex-post equilibrium} if at most $N$ such comparisons suffice for every agent, type, deviation, and earliest point of departure. A 1-framing ex-post equilibrium is precisely an obvious ex-post equilibrium. Allowing a separate comparison for every possible opponents' type profile gives ordinary ex-post equilibrium. The degree of obviousness of a mechanism together with its prescribed equilibrium is the smallest $N$ for which the prescribed type-strategy profile is an $N$-framing ex-post equilibrium in that mechanism.

A majority vote between two alternatives illustrates the idea. Suppose that there is an odd number of at least three voters and each voter strictly prefers one alternative. Voting for one's preferred alternative is optimal, but it is not obviously optimal: a deviation may still lead to the preferred alternative, whereas a sincere vote may fail to do so. However, two contingent comparisons suffice. If strictly more than half of the other voters support the voter's unpreferred alternative, that alternative wins regardless of her vote. Otherwise, a sincere vote ensures that her preferred alternative wins. In each event, the worst outcome from sincerity is at least as good as the best outcome from a deviation. Thus the incentive comparison requires two cases even though a single worst-versus-best comparison fails.

Our measure captures one aspect of how simply a designer can explain ex-post optimality to a participant who cannot independently compare the prescribed strategy with a deviation at each opponents' type profile. At each earliest point of departure, the explanation divides the compatible opponents' type profiles into cases and shows, within each case, that the worst payoff from the prescribed strategy is no lower than the best payoff from the deviation. The partition can be chosen separately for each comparison. A measure of $N$ means that every comparison admits such an explanation with at most $N$ cases, but at least one requires $N$ cases even under its smallest feasible partition. Thus the measure records the number of cases required in the most demanding comparison, after minimizing the number of cases subject to the worst-versus-best condition within each case. This leads to an implementation question: for a given bound $K$, can a desired outcome rule be implemented in ex-post equilibrium so that every comparison between the prescribed strategy and a deviation at an earliest point of departure can be verified using at most $K$ cases?

We first establish a gradual revelation principle: whenever a social choice rule can be implemented in an $N$-framing ex-post equilibrium, it can also be implemented by a mechanism in which agents gradually reveal their types, without increasing $N$. This principle makes it possible to derive bounds over all extensive game forms.

We then apply the measure to the allocation of $L\ge2$ homogeneous objects among at least three bidders with nonincreasing integer marginal valuations between zero and $\bar\theta\ge3$. We study implementations of Vickrey rules, which choose efficient allocations and charge opportunity-cost payments. There are three main results.

First, we compare three familiar formats under the same measure and the same Vickrey outcome rule. The sealed-bid Vickrey auction has degree $L\bar\theta+1$. In the first Ausubel auction, bidders observe only the clock and their own bids. The clock stops as soon as the market clears, so an invitation to bid at the next price tells each bidder that demand at the previous price exceeded supply. This reduces the degree to $L\bar\theta+1-\lceil(\bar\theta-1)/L\rceil$. The second Ausubel auction also discloses past aggregate demand, which we call \emph{feedback}, and has degree $(L-1)\bar\theta+1$.

Knowing that the auction is still open rules out some opponents' bids, but leaves the bidder uncertain about how many units she has already secured and what they cost. Opponents' types generating different secured payoffs remain compatible with that decision. Feedback fixes the units already secured and their prices and restricts the payoff variation relevant to the comparison. By resolving uncertainty about already secured payoffs, feedback reduces the number of cases needed to verify sincere bidding. Information disclosure also expands the ways in which bidders can condition their subsequent actions on the auction's history. In the Ausubel auction with feedback, sincere bidding is generally not dominant, but its ex-post optimality can be explained using fewer case distinctions.

Second, the lowest attainable degree of obviousness among all ex-post implementations of a Vickrey rule is
\[
 \left\lfloor\frac L2\right\rfloor\bar\theta+1.
\]
In every ex-post implementation of a Vickrey rule, some comparison requires at least this many cases under worst-versus-best verification. We construct an auction that attains this bound. Let $\ell^*=\lfloor(L+1)/2\rfloor$. The auction asks bidders to reveal their types in weakly increasing order of their $\ell^*$-th marginal valuations, $\theta_{i\ell^*}$, and discloses the set of bidders who have not yet revealed their types, together with relevant previously reported values. The Ausubel auction with aggregate-demand feedback attains the unrestricted bound when $L=2$, but another implementation is simpler when $L\ge3$.

Third, the auction we construct can allow a bidder to change another bidder's payoff through a deviation that leaves her own payoff unchanged for every opponents' type profile compatible with her information. We rule out this possibility through \emph{payoff non-bossiness}. At any earliest point of departure, if a deviation leaves the bidder's own payoff unchanged throughout the compatible set of opponents' types, it must leave every other bidder's payoff unchanged at each profile in that set. The condition concerns the effects of a deviation when the bidder has no remaining payoff stake in the comparison between the sincere strategy and that deviation.

Among ex-post implementations satisfying payoff non-bossiness, the minimum degree of obviousness is $(L-1)\bar\theta+1$. The Ausubel auction with aggregate-demand feedback attains this bound. The additional comparisons required by imposing payoff non-bossiness therefore amount to
\[
 \left[(L-1)\bar\theta+1\right]-\left[\left\lfloor\frac L2\right\rfloor\bar\theta+1\right]
 =\left(\left\lceil\frac L2\right\rceil-1\right)\bar\theta.
\]
This cost is zero for two objects and positive for three or more. The result identifies a precise trade-off between simplifying incentive comparisons and preventing payoff-irrelevant behavior from affecting other bidders.

Finally, we extend the framework to dominant-strategy implementation in finite mechanisms. Here uncertainty is no longer restricted to opponents following the strategies prescribed for their types. The comparison allows arbitrary continuation strategies of opponents and, at a non-singleton information set, different decision nodes. The corresponding measure is at least as large as the ex-post measure for any given dominant-strategy implementation. We also establish a corresponding gradual revelation principle for this dominant-strategy extension. The dominant-strategy requirement ensures optimality against arbitrary opponents' strategies. Our measure records the number of case distinctions needed to verify that optimality.

The rest of the paper is organized as follows. Section~\ref{sec:model} presents the model, defines $N$-framing ex-post equilibrium, and establishes the gradual revelation principle. Section~\ref{sec:auctions} compares the three auction formats and characterizes the simplest Vickrey implementations with and without payoff non-bossiness. Section~\ref{sec_osp} extends the framework to dominant strategies, and Section~\ref{sec:conclusion} concludes. Appendix~\ref{app:extensive} gives the formal game-form definitions. Appendices~\ref{app:gradual}--\ref{app:sp} give the omitted proofs in the order of the results in the text.

\subsection{Related Literature}

\citet{KagelLevin2009} compare the sealed-bid Vickrey auction with two Ausubel auctions, one without feedback and one with feedback about rivals' dropouts. In the first block of two-unit auctions, the mean frequency of sincere bidding on non-winning bids for the higher-valued unit was 18\% in the sealed-bid Vickrey auction, 43\% in the Ausubel auction without feedback, and 83\% in the Ausubel auction with feedback (their Table~2). This ordering is consistent with our ranking of the three formats.\footnote{In the no-feedback treatment of \citet{KagelLevin2009}, the clock runs to a preset price even if the market has already cleared (\href{https://www.asc.ohio-state.edu/kagel.4/MultunitVick.instructions.pdf}{instructions, pp.~11--14}). An invitation to bid therefore rules out no opponents' types, and our measure takes the same value as in the sealed-bid Vickrey auction. As discussed below, \citet[Section~4.1.2]{NagelSaitto2026} also compare the Ausubel auction with the sealed-bid Vickrey auction and obtain a result similar to ours. Like us, they consider an Ausubel auction in a setting different from that of \citet{KagelLevin2009}. Namely, using a measure different from ours, they show that an Ausubel auction in which the clock stops as soon as the market clears is simpler than the sealed-bid Vickrey auction. Their measure counts the continuation plans that a bidder must compare at a single decision, and she need not yet compare plans that coincide until new information arrives. If the clock instead runs to a preset price, no information about her opponents' bids arrives as the price rises. The bidder must then compare entire demand schedules at the outset, as in the sealed-bid Vickrey auction, and their measure takes the same value in the two formats.} Other experiments also compare static and dynamic auctions for multiple units. \citet{KagelLevin2001} compare sealed-bid and ascending-clock uniform-price auctions, where the clock auction reports rivals' dropout prices, and also study a dynamic Vickrey auction. \citet{ManelliEtAl2006} compare the sealed-bid Vickrey auction with the Ausubel auction, \citet{EngelmannGrimm2009} study both among five multi-unit auction formats, and \citet{MasudaEtAl2022} compare both with and without advice on strategy-proofness. In each of these comparisons, bidding without such advice is closer to the equilibrium prediction in the dynamic auction than in the static one.

Even if a dominant strategy exists for a given mechanism, agents need not recognize it.
Our starting point is the distinction between incentive compatibility and the contingent reasoning needed to understand the prescribed behavior.
\citet{Li2017OSP} formalizes this distinction through obvious strategy-proofness, and \citet{Li2017OXP} extends the worst-versus-best comparison to ex-post equilibrium.
Our main auction analysis retains the latter equilibrium perspective and allows the incentive comparison to be made event by event.
Section~\ref{sec_osp} develops the analogous dominant-strategy measure.
Our ex-post measure can therefore distinguish mechanisms even when none admits an obvious ex-post equilibrium, and the dominant-strategy measure can distinguish mechanisms even when none admits an obvious dominant strategy equilibrium.
Our focus is the number of events needed within a comparison between two strategies.
By contrast, \citet{PyciaTroyan2023} study which of an agent's own future decisions she plans for when establishing optimality.
They call this set of decisions her \emph{planning horizon}.
Our gradual-revelation approach also relates to the revelation principles for obvious strategy-proofness developed by \citet{AshlagiGonczarowski2018}, \citet{BadeGonczarowski2017}, and \citet{Mackenzie2020}.

\citet{ZhangLevin2021} is particularly close in allowing agents to reason event by event rather than state by state.
Their partition-dominance approach evaluates incentives relative to a specified partition.
We instead minimize the number of events needed for each comparison between the prescribed strategy and a deviation, allowing the partition to depend on that comparison.
Taking the largest of these requirements yields a numerical measure.
The measure therefore captures the number of cases that a designer must address in the most demanding comparison when explaining ex-post optimality through conditional worst-versus-best comparisons.

\citet{NagelSaitto2026} develop a different measure of complexity for strategy-proof mechanisms.\footnote{Interestingly, they also study the Ausubel auction, using a measure different from ours. We obtained our initial results on the Ausubel auction independently, without knowing of their work.}
Their measure counts continuation plans that remain to be compared after applying evident reductions.
These reductions represent the removal of continuation plans that can be ruled out without costly contingent reasoning.
Our measure instead quantifies the number of events needed \emph{within a comparison} between two strategies.
Nagel and Saitto explicitly abstract from how costly a comparison is once it requires contingent reasoning.
The two measures consequently address different dimensions of strategic reasoning; neither should be interpreted as a numerical rescaling of the other.
The equilibrium restrictions in the main auction analyses also differ: their analysis is based on dominant strategies, whereas our ex-post analysis considers opponents following the prescribed strategies for their types.
The dominant-strategy extension in Section~\ref{sec_osp} retains our focus on the number of events within each comparison, so the difference between the objects measured persists under that common incentive requirement.

\citet{NagelSaittoTransparency2026} take a different approach to simplicity beyond dominant strategies.
Their as-if dominance criterion requires that each agent have a coarsely optimal strategy and that every profile of such strategies be an ex-post equilibrium.
Coarse optimality is defined against opponents' behaviors measurable with respect to the coarsest information partition of the game tree.
They study how greater transparency simplifies verification of coarse optimality.
We instead fix a prescribed type-strategy profile, count the minimum number of events needed in each worst-versus-best comparison with a deviation, and take the largest of these requirements.

\citet{NagelSaitto2026} show that an Ausubel auction minimizes their measure among strategy-proof implementations of the VCG outcome. \citet{NagelSaittoTransparency2026} study a more transparent Ausubel auction in which bidders observe each opponent's past demand reports. Our Ausubel auction with feedback reveals only past aggregate demand, following the suggestion of \citet[Section~5.1]{AusubelCramton2004} for clock auctions. They argue that disclosing individual demands could facilitate collusion, and they note that the real-world clock auctions known to them have reported only aggregate demand. This form of feedback corresponds to the aggregate bid information rule, one of the three informational rules under which \citet[Section~II]{Ausubel2004} formulates his auction.\footnote{Reporting only aggregate demand also helps to preserve bidders' privacy. Disclosing individual demands would reveal information about each bidder's valuations to her opponents. Aggregate demand does not in general identify the demand of any individual bidder, yet it lets each bidder determine the units she has already secured and their prices. \citet{Ausubel2004} counts privacy preservation among the advantages of his auction over the sealed-bid Vickrey auction, in the sense that winning bidders need not reveal their entire demand curves.} We rank the sealed-bid Vickrey auction and both of our Ausubel auctions using a single measure of ex-post incentive reasoning. We characterize the minimum number of cases among ex-post implementations, both with and without payoff non-bossiness.

A complementary literature studies how to explain an incentive-compatible rule.
\citet{GonczarowskiHeffetzThomas2026} construct menu descriptions of deferred acceptance and top trading cycles.
Such a description first determines an agent's feasible menu from others' reports and then selects her favorite item using her own report.
They also study the computational resources needed for descriptions that expose strategy-proofness.
Their object is an algorithmic description of a rule; ours is the number of conditional comparisons supporting prescribed behavior at information sets of an implementation.
Our count of cases within incentive comparisons is distinct from description length or computational memory.

\section{The Model}\label{sec:model}

\subsection{Environment}
There are finitely many agents, indexed by $\calN=\{1,\ldots,n\}$. Let $\Theta=\prod_{i\in\calN}\Theta_i$ be the finite set of states. Each agent $i\in\calN$ learns $\theta_i\in\Theta_i$ when the state realization is $\theta=(\theta_i)_{i\in\calN}\in\Theta$. We shall refer to $\theta_i$ as agent $i$'s \emph{type}. Denote by $X$ the set of possible social outcomes. Each agent $i$'s preferences are represented by a utility function $u_i:X\times\Theta_i\to\R$. A profile $(\calN,\Theta,X,(u_i)_{i\in\calN})$ is called an \emph{environment} and is fixed throughout the analysis. The goal of the mechanism designer is represented by a \emph{social choice rule} (SCR) $f:\Theta\to X$, which specifies a desirable outcome at each state $\theta$.

\subsection{Mechanisms}
The designer offers a mechanism to the agents in order to determine the social outcome. Formally, a mechanism is an extensive game form with consequences in $X$; see \citet[Chapter~11]{OsborneRubinstein1994}. We restrict attention to game forms with perfect recall, finite depth, and no chance moves. Let $\calG$ denote the collection of such game forms. The formal definitions are relegated to Appendix~\ref{app:extensive}. We use the notation summarized in Table~\ref{tab:notation}.

\begin{table}[t]
\centering
\caption{Notation for extensive game forms}\label{tab:notation}
\begin{tabular}{lll}
\toprule
Name & Notation & Generic element\\
\midrule
Histories & $H$ & $h$\\
Precedence relation & $\prec$ & \\
Initial history & $h_\emptyset$ & \\
Terminal histories & $Z$ & $z$\\
Player function & $P:H\setminus Z\to\calN$ & \\
Information partition for agent $i$ & $\calI_i$ & $I_i$\\
Actions available at $I_i$ & $A(I_i)$ & $a$\\
Outcome function & $g:Z\to X$ & \\
\bottomrule
\end{tabular}
\end{table}

A \emph{strategy} is a function $s_i:\calI_i\to\bigcup_{I_i\in\calI_i}A(I_i)$ that maps each information set $I_i\in\calI_i$ to an action $s_i(I_i)\in A(I_i)$. A \emph{type-strategy} $\bs_i(\cdot)$ specifies a strategy $\bs_i(\theta_i)$ used by each type $\theta_i$ of agent $i$. We write $s=(s_1,\ldots,s_n)$ for a strategy profile and $\bs=(\bs_1,\ldots,\bs_n)$ for a type-strategy profile. Let $S^G=\prod_{i\in\calN}S_i^G$ and $\bm S^G=\prod_{i\in\calN}\bm S_i^G$ be the sets of strategy profiles and type-strategy profiles in a game form $G$, respectively. For a history $h\in H$ and a strategy profile $s\in S^G$, we denote by $z^G(h,s)$ the terminal history that arises when play starts at $h$ and proceeds according to $s$. Also, we write the resulting utility of agent $i$ as
\[
 u_i^G(h,s,\theta_i)\equiv u_i\bigl(g(z^G(h,s)),\theta_i\bigr).
\]

\subsection{(Obvious) Ex-post Equilibrium}
A solution concept $\mathbf{C}$ is a correspondence that maps each mechanism $G$ to a set of type-strategy profiles $\mathbf{C}(G)\subseteq\bm S^G$. We say that a social choice rule $f$ is \emph{$\mathbf{C}$-implemented} by a pair $(G,\bs)$ of a mechanism and its type-strategy profile if $\bs\in \mathbf{C}(G)$ and $f(\theta)=g(z^G(h_\emptyset,\bs(\theta)))$ for all $\theta\in\Theta$. In particular, a mechanism $G$ is said to $\mathbf{C}$-implement $f$ if there exists a type-strategy profile with which $f$ is $\mathbf{C}$-implemented, and $f$ is said to be $\mathbf{C}$-implementable if there exists a mechanism that $\mathbf{C}$-implements $f$. Our main analysis focuses on ex-post equilibrium notions; Section~\ref{sec_osp} extends the framework to dominant strategies.

\begin{definition}\label{def:xp}
The \emph{ex-post equilibria} of a mechanism $G$, written as $\XP(G)$, consist of all type-strategy profiles $\bs\in\bm S^G$ such that, for any $i\in\calN$, $\theta_i\in\Theta_i$, and $s_i'\in S_i^G$, we have
\begin{equation}\label{eq:xp}
 u_i^G(h_\emptyset,\bs_i(\theta_i),\bs_{-i}(\theta_{-i}),\theta_i)
 \ge
 u_i^G(h_\emptyset,s_i',\bs_{-i}(\theta_{-i}),\theta_i)
 \quad\text{for all }\theta_{-i}\in\Theta_{-i}.
\end{equation}
\end{definition}

To define a stronger solution concept, we review the notion of an earliest point of departure used by \citet{Li2017OSP}. Given distinct strategies $s_i,s_i'\in S_i^G$, an information set $I_i\in\calI_i$ is an \emph{earliest point of departure} of $s_i$ and $s_i'$ if $s_i(I_i)\ne s_i'(I_i)$ and there exist $s_{-i},s_{-i}'\in S_{-i}^G$ such that
\[
 I_i\prec z^G(h_\emptyset,s_i,s_{-i})
 \quad\text{and}\quad
 I_i\prec z^G(h_\emptyset,s_i',s_{-i}').
\]
Under perfect recall, both strategies prescribe the same actions at all of agent $i$'s preceding information sets on a path to $I_i$. Let $\alpha(s_i,s_i')$ be the set of earliest points of departure of $s_i$ and $s_i'$. We say that an information set $I_i$ is \emph{nontrivial} for $s_i$ if there exists some $s_i'$ such that $I_i\in\alpha(s_i,s_i')$, and denote the family of such information sets by $\alpha(s_i)$. For a profile $\bs_{-i}$ of opponents' type-strategies, define the set of opponents' types consistent with reaching $I_i$ by
\begin{equation}\label{eq:compatible-types}
 \tilde{\Theta}_{-i}(I_i,\bs_{-i})
 =\left\{\theta_{-i}\in\Theta_{-i}:
 I_i\prec z^G(h_\emptyset,s_i,\bs_{-i}(\theta_{-i}))
 \text{ for some }s_i\in S_i^G\right\}.
\end{equation}
We say that the opponents' type profiles in $\tilde{\Theta}_{-i}(I_i,\bs_{-i})$ are \emph{compatible} with $I_i$.

In an obvious ex-post equilibrium, the worst possible outcome under an equilibrium strategy should be weakly better than the best possible outcome under any deviation at an earliest point of departure that can be reached when the opponents follow their prescribed type-strategies.

\begin{definition}\label{def:oxp}
The \emph{obvious ex-post equilibria} of a mechanism $G$, written as $\OXP(G)$, consist of all type-strategy profiles $\bs\in\bm S^G$ such that, for any $i\in\calN$, $\theta_i\in\Theta_i$, $s_i'\in S_i^G$, and $I_i\in\alpha(\bs_i(\theta_i),s_i')$ with $\tilde{\Theta}_{-i}(I_i,\bs_{-i})\ne\varnothing$, we have
\begin{align*}
 &\min_{\theta_{-i}\in\tilde{\Theta}_{-i}(I_i,\bs_{-i})}
 u_i^G(h_\emptyset,\bs_i(\theta_i),\bs_{-i}(\theta_{-i}),\theta_i)\\
 &\hspace{15mm}\ge
 \max_{\theta_{-i}\in\tilde{\Theta}_{-i}(I_i,\bs_{-i})}
 u_i^G(h_\emptyset,s_i',\bs_{-i}(\theta_{-i}),\theta_i).
\end{align*}
\end{definition}

Ex-post equilibrium and obvious ex-post equilibrium are two extremes. If $\bs_i(\theta_i)$ is part of an ex-post equilibrium, it best responds to $\bs_{-i}(\theta_{-i})$ for each realization of $\theta_{-i}$. Fix the opponents' types. To compare the two outcomes at this profile, agent $i$ may first need to identify the strategy prescribed for each opponent's type. A deviation by $i$ can change the history an opponent observes, so that the same strategy calls for different actions on the two paths. To verify an obvious ex-post equilibrium, $i$ need only compare the lowest payoff she can obtain from her prescribed strategy with the highest payoff she can obtain from the deviation, over all compatible opponents' types. These bounds suffice even if she cannot identify which opponents' types generate particular actions or match their continuations across the two paths.

\subsection{\texorpdfstring{$N$}{N}-Framing Ex-post Equilibrium}\label{subsec:n-framing}
Let $G$ be a mechanism that has at least one ex-post equilibrium, and let $\bs\in\XP(G)$. Given an agent $i$ of type $\theta_i$ and a nontrivial information set $I_i$, the set $\tilde{\Theta}_{-i}(I_i,\bs_{-i})$ in \eqref{eq:compatible-types} describes the uncertainty that agent $i$ faces when making a decision at $I_i$. We interpret a partition $\calT$ of this set as a description of contingencies that may be used by agent $i$ to confirm that her strategy is optimal, and refer to it as a \emph{frame}. We call each element $T\in\calT$ a \emph{cell} of the frame, or simply a \emph{case}. Return to the majority vote in Section~\ref{sec:introduction}. Suppose that there are three voters and that voter $i$ prefers $A$ to $B$. A frame with two cells suffices. In the first cell, both other voters prefer $B$. Either vote by $i$ then elects $B$. In the second cell, at least one other voter prefers $A$. Voting for $A$ then guarantees $A$, so even the best outcome from voting for $B$ is no better. Pooling the two cells would make the comparison fail. A sincere vote can lose when both other voters prefer $B$, while a vote for $B$ can still elect $A$ when both others prefer $A$.

In each cell of a frame, the agent compares the lowest payoff from her prescribed strategy with the highest payoff from the deviation. In a dynamic mechanism the agent need not match each opponent's continuation after following her prescribed strategy to that opponent's continuation after a deviation. Moreover, in making this comparison, she does not need to know which type profile in a cell leads to which outcome under either strategy. The comparison in a cell uses only two sets: the outcomes that the prescribed strategy can yield against the type profiles in the cell, and the outcomes that the deviation can yield against them. Every outcome in the first set must be at least as good for her as every outcome in the second. It therefore suffices to know that the compatible opponents' type profiles can be partitioned into cells with this property. In the second cell of the majority vote, for instance, a vote for $A$ always elects $A$, while a vote for $B$ elects $A$ for some preferences of the other voters and $B$ for the others. Voter $i$ need not know which of these preferences lead to which outcome.

Recall that an ex-post equilibrium strategy best responds to $\bs_{-i}(\theta_{-i})$ for each possible $\theta_{-i}$. Thus, the finest frame
$\{\{\theta_{-i}\}:\theta_{-i}\in\tilde{\Theta}_{-i}(I_i,\bs_{-i})\}$
always permits verification of optimality. For an obvious ex-post equilibrium strategy, the coarsest frame $\{\tilde{\Theta}_{-i}(I_i,\bs_{-i})\}$ suffices. The cardinality $|\calT|$ is the number of cases used in this verification.

\begin{definition}\label{def:n-framing}
For any positive integer $N$, the \emph{$N$-framing ex-post equilibria} of a mechanism $G$, written as $\XP^N(G)$, consist of all type-strategy profiles $\bs\in\bm S^G$ such that, for any $i\in\calN$, $\theta_i\in\Theta_i$, $s_i'\in S_i^G$, and $I_i\in\alpha(\bs_i(\theta_i),s_i')$ with $\tilde{\Theta}_{-i}(I_i,\bs_{-i})\ne\varnothing$, there exists a frame $\calT$ of $\tilde{\Theta}_{-i}(I_i,\bs_{-i})$ with $|\calT|\le N$ for which
\begin{equation}\label{eq:framing}
 \min_{\theta_{-i}\in T}
 u_i^G(h_\emptyset,\bs_i(\theta_i),\bs_{-i}(\theta_{-i}),\theta_i)
 \ge
 \max_{\theta_{-i}\in T}
 u_i^G(h_\emptyset,s_i',\bs_{-i}(\theta_{-i}),\theta_i)
 \quad\text{for all }T\in\calT.
\end{equation}
\end{definition}

Condition~\eqref{eq:framing} gives the designer a way to explain why an agent of a given type should follow her prescribed strategy at an earliest point of departure.
For each deviation, the designer can give her a frame in which the worst prescribed payoff in each cell is at least as high as the best deviation payoff in that cell.
Two opponents' type profiles that must be distinguished to rule out one deviation may be treated together for another.
The designer can therefore tailor the frame to the agent, her type, the deviation, and the information set.
In an $N$-framing ex-post equilibrium, at most $N$ cells suffice for every such comparison.\footnote{Equivalently, a frame may be represented by $N$ labeled cells, allowing empty cells and imposing the comparison only on nonempty cells. Using at most $N$ nonempty cells avoids this padding convention without changing the solution concept or the measure.}

Clearly, $\XP^N(G)\subseteq\XP^{N'}(G)$ whenever $N\le N'$, $\XP^1(G)=\OXP(G)$, and $\XP^N(G)=\XP(G)$ for $N\ge\max_{i\in\calN}|\Theta_{-i}|$. Therefore, for $\bs\in\XP(G)$, the number
\begin{equation}\label{eq:complexity}
 M^{\rm XP}(G,\bs)
 =\min\{N\ge1:\bs\in\XP^N(G)\}
\end{equation}
is well defined. We interpret it as a degree of obviousness: a lower value means that fewer contingent comparisons suffice to verify every equilibrium-versus-deviation comparison. The measure ranks mechanism--equilibrium pairs, which is important when the same game form admits more than one ex-post equilibrium.

\subsection{Gradual Revelation Principle}\label{subsec:gradual}
Obviousness depends on the fine details of extensive game forms, so the standard direct revelation principle cannot be applied to an $N$-framing ex-post equilibrium. Instead, we develop an alternative principle. The same bound on the number of framing comparisons can always be achieved by what we call a \emph{gradual revelation mechanism}.

\begin{definition}\label{def:gradual}
A mechanism $G$ is a gradual revelation mechanism if, for each agent $i$, there is a correspondence $\Phi_i:H\twoheadrightarrow\Theta_i$ assigning a nonempty set of types to each history and satisfying the following conditions.
\begin{enumerate}
\item[(i)] $\Phi_i(h_\emptyset)=\Theta_i$.
\item[(ii)] For any nonterminal history $h$, if $P(h)=i$, then $\{\Phi_i(h,a)\}_{a\in A(h)}$ is a partition of $\Phi_i(h)$. If $P(h)\ne i$, then $\Phi_i(h,a)=\Phi_i(h)$ for all $a\in A(h)$.
\item[(iii)] $\Phi_i(h)=\Phi_i(h')$ and $\Phi_i(h,a)=\Phi_i(h',a)$ whenever $h,h'\in I_i$ for some $I_i\in\calI_i$ and $a\in A(I_i)$.
\end{enumerate}
\end{definition}

We call $\{\Phi_i\}_{i\in\calN}$ a \emph{revelation process}. At history $h$, the set $\Phi_i(h)$ contains the types of agent $i$ consistent with her previous announcements. When she moves, her available actions correspond to the subsets in a partition of $\Phi_i(h)$. She selects one of these subsets, and the mechanism retains exactly the types in that subset. Thus $\Phi_i(h)$ can only shrink as play proceeds.

In the matching mechanisms of \citet[Definition~1, p.~409]{AshlagiGonczarowski2018}, a participant's successive answers identify which preference rankings are still possible. \citet[Theorem~3.1, p.~8]{BadeGonczarowski2017} establish a gradual revelation principle for obvious strategy-proofness. Proposition~\ref{prop:gradual} below shows that gradual revelation also preserves the bound $N$ on the number of cells needed for each comparison in ex-post implementation.

A type-strategy $\bs_i$ is \emph{sincere} for a gradual revelation mechanism if
\[
 \theta_i\in\Phi_i\bigl(I_i,\bs_i(\theta_i)(I_i)\bigr)
 \quad\text{whenever }\theta_i\in\Phi_i(I_i).
\]
Condition~(iii) of Definition~\ref{def:gradual} ensures that $\Phi_i(I_i)\equiv\Phi_i(h)$ and $\Phi_i(I_i,a)\equiv\Phi_i(h,a)$ are well defined for $h\in I_i$. At information sets inconsistent with her type, a sincere type-strategy is completed by any admissible action.

\begin{withproof}{app:gradual}
\begin{proposition}\label{prop:gradual}
If a social choice rule $f$ is $\XP^N$-implementable, then there exist a gradual revelation mechanism and a sincere type-strategy profile $(\widehat{G},\widehat{\bs})$ that $\XP^N$-implement $f$.
\end{proposition}
\end{withproof}

\section{Multi-unit Auctions and Information Feedback}\label{sec:auctions}

\subsection{The setting}\label{sec:auction-setting}
There are $L\geq2$ homogeneous objects to be allocated among $n\geq3$ bidders,
$\calN=\{1,\ldots,n\}$. An assignment is an $n$-dimensional vector
$y=(y_1,\ldots,y_n)\in\Z_+^n$ subject to the feasibility constraint
$\sum_{i\in\calN}y_i\leq L$, where $y_i$ denotes the quantity assigned to
agent $i$. Denote by $Y$ the set of all assignments. A type of each agent $i$
is a vector of nonincreasing marginal valuations,
$\theta_i=(\theta_{i1},\ldots,\theta_{iL})\in\{0,1,\ldots,\bar\theta\}^L$,
where $\theta_{i1}\geq\cdots\geq\theta_{iL}$ and $\bar\theta\geq3$ is an integer.
Let $\Theta_i$ be the set of all such types and
$\Theta=\prod_{i\in\calN}\Theta_i$. Thus the type domain is the same for
every bidder. The outcome space is $X=Y\times\R^n$.
An outcome takes the form $(y,p_1,\ldots,p_n)$, where $p_i$
is agent $i$'s payment to the auctioneer. Preferences are quasi-linear:
\[
 u_i(y,p_1,\ldots,p_n;\theta_i)
 =\sum_{\ell=1}^{y_i}\theta_{i\ell}-p_i.
\]
For each profile $\theta\in\Theta$, write $\theta[k]$ and $\theta_{-i}[k]$
for the $k$th highest marginal valuation in $\theta$ and $\theta_{-i}$,
respectively. As before, a social choice rule specifies an outcome for each
type profile. We write $f=(y,p_1,\ldots,p_n)$, with each component mapping
a type profile into the corresponding outcome component. We are particularly
interested in the following efficient social choice rules.

\Needspace{6\baselineskip}
\begin{definition}\label{def:vickrey}
A \emph{Vickrey rule} is a social choice rule
$f^*=(y^*,p_1^*,\ldots,p_n^*)$ such that, for every $\theta\in\Theta$:
\begin{enumerate}
\item the assignment is efficient:
\[
 y^*(\theta)\in
 \mathop{\rm arg\,max}_{y\in Y}
 \sum_{i\in\calN}\sum_{\ell=1}^{y_i}\theta_{i\ell};
\]
\item each agent's payment is
\begin{equation}\label{eq:vickrey-payment}
 p_i^*(\theta)=\sum_{\ell=1}^{y_i^*(\theta)}\theta_{-i}[L+1-\ell].
\end{equation}
\end{enumerate}
\end{definition}

Thus a Vickrey rule allocates objects to the highest marginal valuations
and may break ties among equal marginal valuations in any way. Objects with zero marginal
value need not be allocated. The payment for an object is the opportunity
cost of assigning that unit to the winning bidder. The efficient-allocation
requirement specifies which marginal values receive objects; the payment
formula then determines the associated transfers.

When $f^*$ is viewed as a static mechanism in which each bidder is asked to
reveal her type simultaneously, we call it a \emph{Vickrey auction}. Let $G^{\rm V}$
denote such an auction for an arbitrary Vickrey rule, and let
$\bs^{\rm V}$ be the sincere type-strategy profile, so that
$\bs_i^{\rm V}(\theta_i)=\theta_i$ for every $i$ and $\theta_i$. As is well
known, $\bs^{\rm V}\in\XP(G^{\rm V})$. Our first task is to compute its
degree of obviousness for comparison with dynamic auctions.

\begin{withproof}{app:proof-vickrey}
\begin{lemma}\label{prop:vickrey}
The sincere type-strategy profile in the Vickrey auction satisfies $M^{\rm XP}(G^{\rm V},\bs^{\rm V})=L\bar\theta+1$.
\end{lemma}
\end{withproof}

To obtain an upper bound, partition
opponents' type profiles according to the bidder's utility under sincere
bidding. Within each cell, this utility is constant, and ex-post optimality
bounds the payoff from any deviation by that same value. Since sincere
utility is an integer between $0$ and $L\bar\theta$, at most $L\bar\theta+1$
cells suffice (Lemma~\ref{lem:truthrange} in Appendix~\ref{app:frame-bounds}). For the converse, consider a bidder with
type $(\bar\theta,\ldots,\bar\theta)$ who instead reports
$(\bar\theta,\ldots,\bar\theta,\bar\theta-1)$. For each
$r\in\{0,\ldots,L\bar\theta\}$, there is an opponents' type profile at
which both reports give this bidder utility $r$. Profiles corresponding to
different values of $r$ must belong to different cells of any frame that
verifies the prescribed strategy against this deviation (Lemma~\ref{lem:equalpayoffs} in Appendix~\ref{app:frame-bounds}). Lemma~\ref{prop:vickrey} holds for every Vickrey rule, regardless of how it breaks ties. When we compare the three formats, $G^{\rm V}$ is the Vickrey auction for the Vickrey rule defined in Section~\ref{sec:ausubel-no-feedback}, so that all three formats implement the same rule.

\subsection{The Ausubel auction without feedback}\label{sec:ausubel-no-feedback}

We first describe an Ausubel auction \citep{Ausubel2004} in which the clock stops as soon as the market clears. Until then, bidders see the current price and their own bids. They receive no reports of rivals' demands, secured units, or payments. We call this the Ausubel auction \emph{without feedback}. An invitation to bid at the next price tells each bidder that the market has not yet cleared. We then introduce aggregate-demand feedback in Section~\ref{sec:ausubel}.

Set $T=\bar\theta$. Prices start at zero and rise by one up to $T$, with $p^t=t$ in each round reached. At any such round $t<T$, bidder $i$ privately submits a demand
$0\leq y_i^t\leq y_i^{t-1}$, with $y_i^{-1}=L$. Set $y_i^T=0$ if $T$ is reached.

The auctioneer keeps a separate record of the quantities used to calculate
allocations and payments. Initialize the cumulative clinch, that is, the number of units that bidder $i$ has already secured, at $C_i^{-1}=0$
and the retained quantity at $d_i^{-1}=L$. At each round $t$ that is reached, the auctioneer sets
$d_i^t=\max\{y_i^t,C_i^{t-1}\}$. The calculation retains every unit
already secured by $i$, even if her submitted demand falls below that
quantity. The auctioneer uses the retained quantities to decide whether
to continue. If $\sum_i d_i^t>L$ and $t<T$, the cumulative and newly
clinched quantities are
\begin{equation}\label{eq:ausubel-clinch}
 C_i^t=\max\left\{0,L-\sum_{j\ne i}d_j^t\right\},
 \qquad c_i^t=C_i^t-C_i^{t-1}.
\end{equation}
The auctioneer records the $c_i^t$ new units at price $t$ and then raises
the price by one.

Otherwise, the clock stops at price $t$, and we call round $t$ the \emph{final round}. The auctioneer
uses the retained quantities to determine the final allocation under the
following rules, where total demand is $\sum_i d_i^t$.
\begin{enumerate}
\item If $t=0$ and total demand is at most $L$, or if total demand equals
$L$, set $y_i^*=d_i^t$ for every $i$.
\item If $t\geq1$ and total demand is less than $L$, choose an assignment
satisfying
\begin{equation}\label{eq:ausubel-rationing}
 \sum_i y_i^*=L,\qquad d_i^t\leq y_i^*\leq d_i^{t-1}
 \quad\text{for every }i.
\end{equation}
\end{enumerate}
These cases also cover the highest price: $y_i^T=0$ gives $d_i^T=C_i^{T-1}$, and the total quantity already clinched is at most $L$.
At the final round $t$, set $C_i^t=y_i^*$ and
$c_i^t=y_i^*-C_i^{t-1}$. Each agent's total payment is
\begin{equation}\label{eq:ausubel-payment}
 p_i^*=\sum_{p=0}^{t}p c_i^p.
\end{equation}
The bounds in \eqref{eq:ausubel-rationing} preserve previously clinched units, because $y_i^*\ge d_i^t\ge C_i^{t-1}$. An assignment satisfying \eqref{eq:ausubel-rationing} exists. Indeed, the clock continued after round $t-1$, so $\sum_i d_i^{t-1}>L$, and \eqref{eq:ausubel-clinch} then gives $C_i^{t-1}\le d_i^{t-1}$. Together with $y_i^t\le y_i^{t-1}\le d_i^{t-1}$, this gives $d_i^t\le d_i^{t-1}$ for every $i$. Since $\sum_i d_i^t<L<\sum_i d_i^{t-1}$ in case~2, the remaining $L-\sum_i d_i^t$ units can be assigned within the bounds.
The auctioneer announces the final allocation and payments immediately. No further bids are collected.

In case~2, the bidders with $d_i^t<d_i^{t-1}$ are tied for the remaining $L-\sum_i d_i^t$ units: all of them reduced their retained quantities at the same price $t$, and together they gave up more units than remain. We call a rule that selects the assignment in case~2, among those satisfying \eqref{eq:ausubel-rationing}, a \emph{tie-breaking rule}. For our tie-breaking rule, we follow \citet[Section~III]{Okamoto2018} in giving each bidder in turn as many remaining units as her retained quantity $d_i^{t-1}$ in the preceding round permits. If the order of the bidders is fixed, however, the sincere type-strategy profile of the Ausubel auction with feedback in Section~\ref{sec:ausubel} violates the payoff non-bossiness condition of Section~\ref{sec:nonbossy}: a bidder can change a rival's payoff while leaving her own payoff unchanged at every compatible profile. We therefore modify the rule slightly. Bidders are visited in a cyclic order, and the bidder at which this order starts depends on the retained quantities at price $t-1$. When every bidder retained all $L$ units at price $t-1$, the remaining units are instead assigned according to the retained quantities at price $t$.\footnote{Under our tie-breaking rule, sincere bidding is also an ex-post perfect equilibrium of the Ausubel auctions with and without feedback in the sense of \citet{Ausubel2004} and \citet{Okamoto2018}: after any sequence of earlier bids, sincere or not, bidding sincerely in the remaining rounds is optimal for each bidder at every type profile when the other bidders do the same.} See also \citet{Ausubel2018} on the choice of a tie-breaking rule.

Fix the cyclic order $1,2,\ldots,n,1$ and write $i^+$ and $i^-$ for the successor and predecessor of $i$, so that $n^+=1$ and $1^-=n$. Consider case~2, in which the clock stops at a price $t\ge1$ with $\sum_i d_i^t<L$. First give each bidder $i$ her retained quantity $d_i^t$. The remaining $L-\sum_i d_i^t$ units are assigned as follows.

Suppose first that $d_j^{t-1}<L$ for some bidder $j$. Let $m$ be the lowest-indexed bidder with the smallest retained quantity at price $t-1$:
\[
 m=\min\mathop{\rm arg\,min}_{j\in\calN}d_j^{t-1}.
\]
Visit the bidders in the cyclic order that starts at $m^+$ and ends at $m$. When bidder $j$ is reached, give her the smaller of $d_j^{t-1}-d_j^t$ and the number of units that are still unassigned. Because $\sum_j d_j^{t-1}>L$, we have $\sum_j(d_j^{t-1}-d_j^t)>L-\sum_j d_j^t$. Hence all $L$ units are assigned in one pass, and the resulting assignment $y^*$ satisfies \eqref{eq:ausubel-rationing}.

Suppose next that $d_j^{t-1}=L$ for every bidder $j$. If $d_j^t>0$ for some $j\ge3$, bidder~2 receives all remaining units. If $d_j^t=0$ for every $j\ge3$ and $d_2^t>0$, bidder~1 receives all remaining units. If $d_j^t=0$ for every $j\ge2$, bidder~1 receives all remaining units but one, and the last unit goes to bidder~2 if $d_1^t\le L-2$ and to bidder~3 if $d_1^t=L-1$. In each case no bidder receives more than $L$ units in total, so $y^*$ again satisfies \eqref{eq:ausubel-rationing}.

For a price $p$, let $Q(p;\theta_i)=|\{\ell:\theta_{i\ell}>p\}|$ be the
sincere demand of type $\theta_i$. Write $G^{\rm A^0}$ for this mechanism.
To describe simultaneous bidding in the game tree, let lower-indexed bidders move first within a round, without observing current-round bids. Bidder $i$ observes only the current price and her own past bids. Hence two of her decision histories in round $t$ belong to the same information set if and only if they contain the same own past bids $(y_i^{\tau})_{0\le\tau<t}$. We write $I_i^t$ for such an information set.
A strategy $s_i$ specifies the demand $y_i^t=s_i(I_i^t)$ to submit at each information set. Under
the sincere type-strategy profile $\bs^{\rm A^0}$, bidder $i$ submits
\[
 \bs_i^{\rm A^0}(\theta_i)(I_i^t)
 =\min\{y_i^{t-1},Q(t;\theta_i)\}.
\]
Along the sincere path this demand equals $Q(t;\theta_i)$. The minimum
ensures an admissible bid after any earlier demand reduction.

For each $\theta\in\Theta$, let $f^*(\theta)$ be the outcome of $G^{\rm A^0}$ when every bidder $i$ follows $\bs_i^{\rm A^0}(\theta_i)$. The assignment in $f^*(\theta)$ is efficient, and the payments are those in the definition of Vickrey rules, given by \eqref{eq:vickrey-payment}. Hence $f^*$ is a Vickrey rule (see Step~2 in Appendix~\ref{app:proof-no-feedback}). When all bidders bid sincerely, the bidders who are tied in case~2 value the units for which they are tied at exactly the price $t$ of the final round. The tie-breaking rule therefore determines how $f^*$ breaks ties among equal marginal valuations. In the comparison of the three formats, $f^*$ denotes this Vickrey rule, and $G^{\rm V}$ is the Vickrey auction that selects $f^*(\theta)$ at each profile $\theta$ of reports. Because a bidder in $G^{\rm A^0}$ observes only the current price and her own past bids, each of her strategies submits the same demand schedule $(y_i^t)_{t<T}$ whatever the other bidders do, as long as the clock continues. There is exactly one type $\theta_i'$ with $Q(t;\theta_i')=y_i^t$ for every $t<T$, so choosing a strategy in $G^{\rm A^0}$ amounts to reporting a type in $G^{\rm V}$. Since sincere reporting is a dominant strategy in $G^{\rm V}$, sincere bidding is a dominant strategy in $G^{\rm A^0}$, and when all bidders follow it the outcome is $f^*(\theta)$.

\begin{withproof}{app:proof-no-feedback}
\begin{lemma}\label{prop:ausubel-no-feedback}
The sincere type-strategy profile in the Ausubel auction without feedback satisfies $M^{\rm XP}(G^{\rm A^0},\bs^{\rm A^0})=L\bar\theta+1-\lceil(\bar\theta-1)/L\rceil$.
\end{lemma}
\end{withproof}

The proof uses a deviation that reduces demand from $L$ to $L-1$ at a positive price. Under our tie-breaking rule, the bidder can still receive the last unit, which is what makes the bound tight.\footnote{The measure for the Ausubel auction without feedback depends on the tie-breaking rule. For every tie-breaking rule it is at least $(L-1)\bar\theta+1$ and at most the value in Lemma~\ref{prop:ausubel-no-feedback}, which is strictly below $L\bar\theta+1$. Both bounds are attained by some tie-breaking rule (see the remark at the end of Appendix~\ref{app:proof-no-feedback}). Under the measure of \citet{NagelSaitto2026}, the complexity of the Ausubel auction without feedback may also depend on the tie-breaking rule.} For example, take two units and values in $\{0,1,2,3\}$. A bidder who still demands both units when the clock reaches price one knows that a rival wanted at least one unit at price zero. The profile in which all rival values are zero has already been ruled out. In this example the most demanding comparison needs six cases, compared with seven under sealed bidding.

\subsection{The Ausubel auction with feedback}\label{sec:ausubel}

We now add aggregate-demand feedback to the auction described in
Section~\ref{sec:ausubel-no-feedback}. At clock price $t$, before submitting
her bid, bidder $i$ observes her own past bids
$(y_i^{\tau})_{0\leq\tau<t}$ and the aggregate bids of her opponents in each
past round, $(\sum_{j\ne i}y_j^{\tau})_{0\leq\tau<t}$. The auctioneer discloses only
the total across opponents in each completed round. Current-round bids
remain private. From the two vectors $i$ can recover her past clinches
and payments.

As in Section~\ref{sec:ausubel-no-feedback}, the clock prices are
$p^t=t$ for $t=0,1,\ldots,T$, with $T=\bar\theta$.
Initialize $C_i^{-1}=0$ and $y_i^{-1}=L$. Because past clinches are now observed,
admissible bids satisfy
\begin{equation}\label{eq:ausubel-bid-bounds}
 C_i^{t-1}\leq y_i^t\leq y_i^{t-1}.
\end{equation}
The first restriction prevents an agent from bidding for fewer units than
she has already clinched. The second requires a weakly downward-sloping
demand curve.

Thus the retained quantity in the allocation procedure of
Section~\ref{sec:ausubel-no-feedback} is simply $d_i^t=y_i^t$.
The clinching and payment rules remain \eqref{eq:ausubel-clinch} and \eqref{eq:ausubel-payment}. When the clock stops, the final allocation is determined by cases~1 and~2 of Section~\ref{sec:ausubel-no-feedback} and the same tie-breaking rule. Bidders now also bid at the highest price $T$, subject to \eqref{eq:ausubel-bid-bounds}, so $\sum_i y_i^T>L$ is possible. In that case the clock also stops at $T$, and the tie-breaking rule is applied with $C_i^{T-1}$ in place of $d_i^t$ and $y_i^T$ in place of $d_i^{t-1}$, so that $C_i^{T-1}\le y_i^*\le y_i^T$ for every $i$.

Let $G^{\rm A}$ denote the extensive game form defined by this auction. A history
at the beginning of time $t$ is the list of earlier bids,
\[
 h^t=(y_1^{t'},\ldots,y_n^{t'})_{t'<t},
\]
subject to the bidding constraints and the requirement that no earlier
round has terminated the auction. As in Section~\ref{sec:ausubel-no-feedback}, lower-indexed bidders move first within a round,
without observing current-round bids. A decision history of agent $i$
then has the form
$h_i^t=(h^t,y_1^t,\ldots,y_{i-1}^t)$. Two such histories belong to the same
information set if they yield the same two observed vectors. Hence
\begin{equation}\label{eq:aggregate-information}
 I_i^t(h^t)=\left\{\bar h_i^t:
 \begin{array}{l}
 \displaystyle\sum_{j\ne i}y_j^{t'}=\sum_{j\ne i}\bar y_j^{t'}
       \quad\text{for every }t'<t,\\[2pt]
 y_i^{t'}=\bar y_i^{t'}\quad\text{for every }t'<t
 \end{array}\right\}.
\end{equation}
A strategy maps each information set in \eqref{eq:aggregate-information} to an admissible bid satisfying
\eqref{eq:ausubel-bid-bounds}.

A sincere bidding type-strategy
prescribes $Q(t;\theta_i)$ whenever the bidding constraints permit it:
\begin{equation}\label{eq:sincere-ausubel}
 \bs_i^{\rm A}(\theta_i)(I_i^t)
 =\min\left\{y_i^{t-1},\max\{Q(t;\theta_i),C_i^{t-1}\}\right\}.
\end{equation}
At the initial information set, \eqref{eq:sincere-ausubel} gives $\bs_i^{\rm A}(\theta_i)(I_i^0)=Q(0;\theta_i)$.
At the highest price $T$, it gives the bid $C_i^{T-1}$, because $Q(T;\theta_i)=0$. Hence the case $\sum_i y_i^T>L$ described above does not arise when all opponents of a bidder $i$ bid sincerely, whatever strategy $i$ follows: \eqref{eq:ausubel-clinch} implies $\sum_{j\ne i}C_j^{T-1}\le L-y_i^{T-1}$, and $y_i^T\le y_i^{T-1}$ by \eqref{eq:ausubel-bid-bounds}.
The sincere type-strategy profile is an ex-post equilibrium and implements
the same Vickrey rule $f^*$ as the auction without feedback. Indeed, when all bidders bid sincerely, the bid in \eqref{eq:sincere-ausubel} equals $\max\{Q(t;\theta_i),C_i^{t-1}\}$ in every round reached. This is the retained quantity $d_i^t=\max\{y_i^t,C_i^{t-1}\}$ that the auctioneer computes in the auction without feedback when bidder $i$ submits the sincere bid $y_i^t=Q(t;\theta_i)$. The two auctions therefore stop at the same price with the same clinches and the same final allocation. The next lemma computes the degree of obviousness of $(G^{\rm A},\bs^{\rm A})$.

\begin{withproof}{app:proof-feedback}
\begin{lemma}\label{prop:ausubel}
The sincere type-strategy profile in the Ausubel auction with aggregate-demand feedback satisfies $M^{\rm XP}(G^{\rm A},\bs^{\rm A})=(L-1)\bar\theta+1$.
\end{lemma}
\end{withproof}

The Ausubel auction differs from the static Vickrey auction in the
outcomes that remain possible after a departure from sincere bidding.
For example, a bidder of type $(\bar\theta,\ldots,\bar\theta)$ who
departs at time zero must demand fewer than $L$ units. She then obtains
at most $L-1$ units, regardless of the opponents' types or her subsequent
choices. This restriction does not apply to a lower report in the
static Vickrey auction. At later information sets, earlier bids and
clinches similarly restrict the remaining payoff variation. These restrictions
reduce the number of cases needed to verify sincere bidding, even though
both formats implement Vickrey outcomes.

\phantomsection\label{app:derivation-comparison}
Combining Lemmas~\ref{prop:vickrey}--\ref{prop:ausubel} gives Proposition~\ref{prop:auction-comparison}.

\begin{withproof}{app:derivation-comparison}
\begin{proposition}\label{prop:auction-comparison}
Let $G^{\rm V}$ be the Vickrey auction for the Vickrey rule $f^*$ of Section~\ref{sec:ausubel-no-feedback}, so that all three formats implement $f^*$. Sincere bidding requires the fewest cases in the Ausubel auction with feedback, strictly more in the Ausubel auction without feedback, and the most in the Vickrey auction:
\[
M^{\rm XP}(G^{\rm A},\bs^{\rm A})<M^{\rm XP}(G^{\rm A^0},\bs^{\rm A^0})\mathrel{<}M^{\rm XP}(G^{\rm V},\bs^{\rm V}).
\]
\end{proposition}
\end{withproof}

At the initial price, all opponents' types are possible in both Ausubel auctions. At a later price, the fact that bidding continues rules out profiles that would already have cleared the market. This is enough to reduce the largest number of cases relative to sealed bidding. When bidders also see past aggregate demand, they can recover how many units they have already secured and at what prices. That further narrows the range of payoffs they must compare.

As the number of bidders $n$ increases, so does the number of opponents'
type profiles, $\prod_{j\ne i}|\Theta_j|$. The three degrees nevertheless depend only on the supply $L$ and the highest possible marginal value $\bar\theta$, independently of the number of bidders $n$. Fix bidder $i$'s type. By \eqref{eq:vickrey-payment}, her sincere Vickrey payoff is $\sum_{\ell=1}^L\max\{0,\theta_{i\ell}-\theta_{-i}[L+1-\ell]\}$. Only the $L$ highest rival marginal values enter this sum. Adding bidders creates more type profiles, but cannot widen the integer payoff range from $0$ to $L\bar\theta$. In the Ausubel auction without feedback, reaching a later price rules out rival profiles that would already have cleared the market. With aggregate-demand feedback, the bidder also knows her past clinches and payments, leaving only the surplus on additional units uncertain.

\subsection{The most obvious auction without an additional restriction}
\label{sec:unrestricted}

We now turn from the comparison of familiar protocols to optimal design in the unrestricted demand environment of Section~\ref{sec:auction-setting}. We first establish a lower bound on the degree of obviousness among ex-post implementations of Vickrey rules and then construct a gradual revelation mechanism that attains it.

In what follows, $\lfloor q\rfloor$ denotes the greatest integer less than or equal to a real number $q$.

\begin{withproof}{app:unrestricted-lower}
\begin{lemma}\label{lem:unrestricted}
If a Vickrey rule $f^*$ is $\XP$-implemented by $(G,\bs^G)$, then
\[
 M^{\rm XP}(G,\bs^G)
 \geq \left\lfloor\frac L2\right\rfloor\bar\theta+1.
\]
\end{lemma}
\end{withproof}

\phantomsection\label{app:derivation-twoobjects}
Lemma~\ref{lem:unrestricted} and Lemma~\ref{prop:ausubel} immediately
imply that the Ausubel auction equipped with sincere bidding attains the
lowest value of $M^{\rm XP}$ when there are only two objects, as stated in Corollary~\ref{prop:twoobjects}.

\begin{withproof}{app:derivation-twoobjects}
\begin{corollary}\label{prop:twoobjects}
Suppose that $L=2$. If $(G,\bs^G)$ implements a Vickrey rule in ex-post equilibrium, then $M^{\rm XP}(G,\bs^G)\ge M^{\rm XP}(G^{\rm A},\bs^{\rm A})$. Thus the Ausubel auction with aggregate-demand feedback attains the unrestricted minimum.
\end{corollary}
\end{withproof}

When $L\geq3$, however, the Ausubel auction does not attain the unrestricted
lower bound. Our next step is to construct a mechanism that does. As we have
seen, a larger type can require more contingent reasoning because the range
of possible utilities is larger. Motivated by this observation, we introduce
a gradual revelation mechanism that provides more information about the
opponents' types to agents with higher types. Agents gradually reveal their
types in the order of their valuations for the left median object
$\theta_{i\ell^*}$, where
\[
 \ell^*\equiv\left\lfloor\frac{L+1}{2}\right\rfloor.
\]
Again, $t=0,1,\ldots,T$, with $T=\bar\theta$, denotes the clock of the auction.

An agent is \emph{active} until she reveals her type. At each time $t$, active agents move in increasing order of their indices.
Each active agent is asked whether her $\ell^*$-th valuation exceeds $t$.
If she answers ``Yes,'' she remains active for the next round. Otherwise,
she reveals her type subject to the constraint $\theta_{i\ell^*}=t$ and leaves
the type-revelation stage. Thus the message space at time $t$ can be
identified with
\begin{align*}
 \Phi_i^t&=\{Y^t\}\cup\{\theta_i\in\Theta_i:\theta_{i\ell^*}=t\},
       &&t=0,\ldots,T-1,\\
 \Phi_i^T&=\{\theta_i\in\Theta_i:\theta_{i\ell^*}=\bar\theta\},
\end{align*}
where $Y^t$ represents the set $\{\theta_i\in\Theta_i:\theta_{i\ell^*}>t\}$
and each type report $\theta_i$ is identified with its singleton set $\{\theta_i\}$.
Write $m_i^t\in\Phi_i^t$ for agent $i$'s message. The auctioneer
continues until all agents have revealed their types and then chooses the
Vickrey outcome at the reported type profile. All $L$ objects are allocated,
including objects with zero reported marginal value. At ties, the agent who
reveals her type last has priority; any remaining ties are resolved by a
fixed order. In particular, if $i$ is the last revealer, then
\[
 \theta_{i\ell}\geq\theta_{-i}[L+1-\ell]\quad\Longrightarrow\quad
 \ell\leq y_i^*(\theta),\qquad \ell=1,\ldots,L.
\]
This auction terminates no later than the end of round $T$.

To complete the description of the game form, define
\begin{align*}
 B_i^t
 &=\{j\in\calN:m_j^{t'}=Y^{t'}\text{ for all }t'<t,
                 \text{ and, if }j<i,\ m_j^t=Y^t\},\\
 \theta_{-B_i^t}^{\mathrm{high}}
 &=\bigl(\theta_{\calN\setminus B_i^t}[L],\ldots,
          \theta_{\calN\setminus B_i^t}[1]\bigr).
\end{align*}
Here $B_i^t$ is the set of agents still active at $i$'s decision node in
round $t$, and $\theta_{-B_i^t}^{\mathrm{high}}$ lists the highest $L$
reported marginal valuations in increasing order. If no agent has yet reported her
type, this vector is $(0,\ldots,0)$. Let $G^*$ denote the game in which both the active set $B_i^t$ and the vector $\theta_{-B_i^t}^{\mathrm{high}}$ are announced at agent $i$'s decision node. Agents know the round and remember their own actions and the announcements they have received.\footnote{If only $\theta_{-B_i^t}^{\mathrm{high}}$ is announced and the active set is not disclosed, the degree increases by one, to $\lfloor L/2\rfloor\bar\theta+2$.}

Since $\theta_{-B_i^t}^{\mathrm{high}}$ is sorted in increasing order, its
$\ell$-th entry is the current price of obtaining an $\ell$-th object if
the remaining opponents add no higher marginal valuations. Agents with
higher median valuations therefore reveal their types after acquiring more
information about the prices of the objects.

A sincere type-strategy prescribes, at every information set compatible
with the agent's type,
\[
 \bs_i(\theta_i)(I_i^t)=
 \begin{cases}
  Y^t,&\theta_{i\ell^*}>t,\\
  \theta_i,&\theta_{i\ell^*}=t.
 \end{cases}
\]
Write $\bs^*$ for the sincere type-strategy profile in $G^*$, with arbitrary admissible completion at information sets inconsistent with the agent's type. It is an ex-post equilibrium: against sincere opponents, a deviation eventually produces a type report, and the resulting allocation and payment are those of a Vickrey rule at that report.

\begin{withproof}{app:unrestricted-upper}
\begin{proposition}\label{prop:unrestricted}
The gradual revelation mechanism $(G^*,\bs^*)$ attains the unrestricted lower bound:
\[
M^{\rm XP}(G^*,\bs^*)=\lfloor L/2\rfloor\bar\theta+1.
\]
\end{proposition}
\end{withproof}

To interpret the equality, consider an agent at a decision in
$G^*$. If she is the only active agent, she knows the full price schedule
and one contingent comparison suffices. Otherwise, an agent who reveals a
type with median value $t$ while another agent remains active can receive
at most $\lfloor L/2\rfloor$ objects. Accordingly, either the sincere
strategy or an immediate deviating report yields utility at most
$\lfloor L/2\rfloor\bar\theta$. The integer utility levels give an upper
bound of $\lfloor L/2\rfloor\bar\theta+1$ on the required number of cells,
which matches Lemma~\ref{lem:unrestricted}.

The unrestricted optimum thus improves upon the Ausubel auction for
$L\geq3$. Section~\ref{sec:nonbossy} examines the additional restriction
under which the Ausubel auction becomes optimal.

\subsection{The Most Obvious Auction with Payoff Non-bossiness}
\label{sec:nonbossy}

Although $G^*$ attains the unrestricted lower bound, an agent may be able to affect another bidder's payoff through a deviation that leaves her own payoff unchanged at every compatible opponents' type profile. The following example illustrates this possibility.

\begin{example}\label{ex:nonbossy}
Suppose that $\calN=\{1,2,3,4\}$, $L=5$, and $\bar\theta=5$. Agent 1 has type $\theta_1=(5,3,2,2,2)$. Consider $G^*$ and an information set $I_1$ at time $t=2$ with $\theta_{-B_1^2}^{\mathrm{high}}=(1,4,4,4,4)$. For instance, sincere play reaches
this information set when
\[
 \theta_2=(4,0,0,0,0),\qquad
 \theta_3=(4,0,0,0,0),\qquad
 \theta_4=(4,4,1,0,0).
\]
The sincere action of agent $1$ at $I_1$ is to reveal $\theta_1$.
However, revealing $\theta_1'=(5,2,2,0,0)$ instead leaves her utility unchanged
for every compatible opponents' type profile. Indeed, the price of her second
object is at least $4$, whereas its marginal value is only $3$; reducing her
reports for the second and subsequent objects therefore has no effect on her
payoff. At the displayed opponents' type profile, the allocation is
$(1,1,1,2)$ under either report. By \eqref{eq:vickrey-payment}, the deviation
changes the bidders' payments from $(1,3,3,5)$ to $(1,2,2,4)$. Agent $2$ thus
gains $1$ in utility while agent $1$'s utility is unchanged. The seller's
revenue falls from $12$ to $9$.
\end{example}

Motivated by this example, we consider a refinement of ex-post equilibrium
that rules out such effects on other bidders' payoffs.

\begin{definition}[Payoff non-bossiness]\label{def:nonbossy}
An ex-post equilibrium $\bs\in\XP(G)$ is
\emph{non-bossy in payoffs} if, for every $i\in\calN$, $\theta_i\in\Theta_i$,
$s_i'\in S_i^G$, and $I_i\in\alpha(\bs_i(\theta_i),s_i')$ with
$\tilde{\Theta}_{-i}(I_i,\bs_{-i})\ne\varnothing$, at least one of the
following conditions holds:
\begin{enumerate}
\item[(i)] There exists
$\theta_{-i}\in\tilde{\Theta}_{-i}(I_i,\bs_{-i})$ such that
\[
 u_i^G(h_\emptyset,\bs_i(\theta_i),\bs_{-i}(\theta_{-i}),\theta_i)
 >
 u_i^G(h_\emptyset,s_i',\bs_{-i}(\theta_{-i}),\theta_i).
\]
\item[(ii)] For every
$\theta_{-i}\in\tilde{\Theta}_{-i}(I_i,\bs_{-i})$ and every $j\ne i$,
\[
 u_j^G(h_\emptyset,\bs_i(\theta_i),\bs_{-i}(\theta_{-i}),\theta_j)
 =
 u_j^G(h_\emptyset,s_i',\bs_{-i}(\theta_{-i}),\theta_j).
\]
\end{enumerate}
\end{definition}

Since $\bs$ is an ex-post equilibrium, failure of condition (i) means
that the deviation leaves agent $i$'s utility unchanged at \emph{every}
compatible opponents' type profile. The definition then requires that it also
leave every other bidder's utility unchanged, evaluated at that bidder's true
type.

The equilibrium in Example~\ref{ex:nonbossy} violates this condition. The next proposition shows that the Ausubel auction with aggregate-demand feedback in Section~\ref{sec:ausubel} attains the lowest degree of obviousness among ex-post implementations of Vickrey rules whose equilibria are non-bossy in payoffs.

\Needspace{10\baselineskip}
\begin{withproof}{app:payoff-nonbossiness}
\begin{proposition}\label{prop:nboptimal}
If $(G,\bs^G)$ implements a Vickrey rule in an ex-post equilibrium that is non-bossy in payoffs, then
\[
M^{\rm XP}(G,\bs^G)\ge M^{\rm XP}(G^{\rm A},\bs^{\rm A})=(L-1)\bar\theta+1.
\]
Moreover, the sincere type-strategy profile $\bs^{\rm A}\in\XP(G^{\rm A})$ is non-bossy in payoffs.
\end{proposition}
\end{withproof}

The equality follows from Lemma~\ref{prop:ausubel}. Thus the lower bound is attained by an ex-post equilibrium satisfying payoff non-bossiness. The proof that $\bs^{\rm A}$ is non-bossy in payoffs uses the tie-breaking rule of Section~\ref{sec:ausubel-no-feedback}.

\section{Extension to Strategy-proof Mechanisms}\label{sec_osp}

So far, we have considered obviousness of ex-post equilibrium, where unknown types of opponents are the source of uncertainty for each agent. We can extend our definition of $N$-framing ex-post equilibrium to the case in which a greater degree of strategic uncertainty exists. Instead of assuming that opponents follow their prescribed type-strategies, we allow them to use arbitrary strategies. Throughout this section, we restrict attention to finite game forms, that is, mechanisms with a finite set of histories $H$. This ensures that the personal state spaces introduced below are finite.

To this end, let us review the definition of strategy-proofness.

\begin{definition}\label{def:sp}
The \emph{dominant strategy equilibria} of a mechanism $G$, written as $\SP(G)$, consist of all type-strategy profiles $\bs\in\bm S^G$ such that, for any $i\in\calN$, $\theta_i\in\Theta_i$, and $s_i'\in S_i^G$, we have
\begin{equation}\label{eq:sp}
 u_i^G(h_\emptyset,\bs_i(\theta_i),s_{-i},\theta_i)
 \ge u_i^G(h_\emptyset,s_i',s_{-i},\theta_i)
 \quad\text{for all }s_{-i}\in S_{-i}^G.
\end{equation}
\end{definition}

Applying \eqref{eq:sp} to each prescribed opponents' strategy profile gives \eqref{eq:xp}, so $\SP(G)\subseteq\XP(G)$. The inclusion can be strict even in the current private-value setting, because an opponent's strategy in a dynamic mechanism may condition on earlier actions. Dominance requires optimality against all such strategies, rather than only those prescribed for opponents' types.

Next, we introduce the definition of obvious strategy-proofness. Upon making a decision at some earliest point of departure $I_i\in\alpha(s_i,s_i')$, an agent faces uncertainty about the continuation strategies $s_{-i}$ of her opponents. In addition, if $I_i$ contains multiple decision nodes, there is uncertainty about which decision node she is at. According to \citet{Li2017OSP}, a strategy $s_i$ obviously dominates $s_i'$ if the minimal payoff from the former is weakly greater than the maximal payoff from the latter on the personal state space $I_i\times S_{-i}^G$.

\begin{definition}\label{def:osp}
The \emph{obvious dominant strategy equilibria} of a mechanism $G$, written as $\OSP(G)$, consist of all type-strategy profiles $\bs\in\bm S^G$ such that, for any $i\in\calN$, $\theta_i\in\Theta_i$, $s_i'\in S_i^G$, and $I_i\in\alpha(\bs_i(\theta_i),s_i')$, we have
\begin{equation}\label{eq:osp}
 \min_{(h,s_{-i})\in I_i\times S_{-i}^G}
 u_i^G(h,\bs_i(\theta_i),s_{-i},\theta_i)
 \ge
 \max_{(h,s_{-i})\in I_i\times S_{-i}^G}
 u_i^G(h,s_i',s_{-i},\theta_i).
\end{equation}
\end{definition}

We invoke a similar argument as before to define the $N$-framing dominant strategy equilibria. In the current case, the personal state space $I_i\times S_{-i}^G$ expresses the contingencies that agent $i$ faces when making a decision at $I_i$. As before, a \emph{frame} refers to a partition $\calT$ of this state space, and its cardinality counts the contingent comparisons used to verify optimality. The continuation payoff at a pair $(h,s_{-i})$ is evaluated starting at $h$; the opponents' strategy need not itself generate the preceding history.

\begin{definition}\label{fsp}
For any positive integer $N$, the \emph{$N$-framing dominant strategy equilibria} of a mechanism $G$, written as $\SP^N(G)$, consist of all type-strategy profiles $\bs\in\bm S^G$ such that, for any $i\in\calN$, $\theta_i\in\Theta_i$, $s_i'\in S_i^G$, and $I_i\in\alpha(\bs_i(\theta_i),s_i')$, there exists a frame $\calT$ of $I_i\times S_{-i}^G$ with $|\calT|\le N$ for which
\begin{equation}\label{def-fsp}
 \min_{(h,s_{-i})\in T}u_i^G(h,\bs_i(\theta_i),s_{-i},\theta_i)
 \ge
 \max_{(h,s_{-i})\in T}u_i^G(h,s_i',s_{-i},\theta_i)
 \quad\text{for all }T\in\calT.
\end{equation}
\end{definition}

The frame may again depend on the agent, her type, the deviation, and the earliest point of departure. The convention of using at most $N$ nonempty cells is the same as in Definition~\ref{def:n-framing}. The following properties relate the definition to the preceding analysis.

\begin{withproof}{app:proof-lemma-sp}
\begin{lemma}\label{lem:sp-properties}
For every finite mechanism $G$, $\SP^N(G)\subseteq\SP^{N'}(G)$ whenever $N\le N'$, and $\SP^1(G)=\OSP(G)$. Moreover,
\[
 \SP^N(G)=\SP(G)
 \quad\text{if}\quad
 N\ge\max\bigl(\{1\}\cup
 \{|I_i\times S_{-i}^G|:i\in\calN,\ I_i\in\calI_i\}\bigr),
\]
and $\SP^N(G)\subseteq\XP^N(G)$ for every positive integer $N$.
\end{lemma}
\end{withproof}

Perfect recall is important here: a strategy that is dominant at the initial history is also optimal against every opponents' continuation at every history in an information set that is an earliest point of departure. Singleton cells therefore suffice to verify a dominant strategy (see Appendix~\ref{app:proof-lemma-sp}). Consequently, for $\bs\in\SP(G)$, the number
\begin{equation}\label{eq:sp-complexity}
 M^{\rm SP}(G,\bs)
 =\min\{N\ge1:\bs\in\SP^N(G)\}
\end{equation}
is well defined and finite. The last inclusion in Lemma~\ref{lem:sp-properties} yields
\begin{equation}\label{eq:xp-sp-comparison}
 M^{\rm XP}(G,\bs)\le M^{\rm SP}(G,\bs)
 \quad\text{for every }\bs\in\SP(G).
\end{equation}
Thus allowing arbitrary opponents' behavior cannot reduce the number of contingent comparisons required for a given mechanism and prescribed equilibrium.

We also have a gradual revelation principle for strategy-proof mechanisms. Implementation is defined as in Section~\ref{sec:model}, using $\SP^N$ as the solution concept and, in this section, restricting to finite mechanisms.

\begin{withproof}{app:proof-prop-sp}
\begin{proposition}\label{prop-rev-SP}
If a social choice rule $f$ is $\SP^N$-implementable, then there exist a gradual revelation mechanism and a sincere type-strategy profile $(\widehat{G},\widehat{\bs})$ that $\SP^N$-implement $f$.
\end{proposition}
\end{withproof}

Suppose that $(G,\bs)$ $\SP^N$-implements $f$. As in the proof of Proposition~\ref{prop:gradual}, $\widehat{G}$ retains only the histories of $G$ that are reached when the agents follow $\bs(\theta)$ for some $\theta\in\Theta$. Each opponents' strategy in $\widehat{G}$ is extended to $G$. Restricting the original frame to the retained histories and these extended strategies preserves the payoff inequalities without increasing its number of cells (see Appendix~\ref{app:proof-prop-sp}).

The static Vickrey auction provides a common benchmark for the measures in \eqref{eq:complexity} and \eqref{eq:sp-complexity}. In the environment of Section~\ref{sec:auctions},
\begin{equation}\label{eq:vickrey-sp}
 M^{\rm SP}(G^{\rm V},\bs^{\rm V})
 =M^{\rm XP}(G^{\rm V},\bs^{\rm V})
 =L\bar\theta+1.
\end{equation}
To see the upper bound in \eqref{eq:vickrey-sp}, fix a bidder, her type, and a deviation. Each personal state $(h,s_{-i})$ determines an opponents' report profile that is unaffected by her own report, since reports are simultaneous. Sincere reporting is optimal against that report profile, and the resulting utility is an integer between zero and $L\bar\theta$. Partition personal states according to this sincere utility. Within each nonempty cell, the sincere payoff is constant and bounds the deviation payoff from above. At most $L\bar\theta+1$ cells suffice. The reverse inequality follows from \eqref{eq:xp-sp-comparison} and Lemma~\ref{prop:vickrey}.

The two measures also coincide for the Ausubel auction without feedback in Section~\ref{sec:ausubel-no-feedback}, where $\bs^{\rm A^0}\in\SP(G^{\rm A^0})$ because sincere bidding is a dominant strategy. For the tie-breaking rule fixed there,
\begin{equation}\label{eq:no-feedback-sp}
 M^{\rm SP}(G^{\rm A^0},\bs^{\rm A^0})
 =M^{\rm XP}(G^{\rm A^0},\bs^{\rm A^0})
 =L\bar\theta+1\mathbin{-}\lceil(\bar\theta-1)/L\rceil.
\end{equation}
The second equality in \eqref{eq:no-feedback-sp} is Lemma~\ref{prop:ausubel-no-feedback}, and the first is proved in Appendix~\ref{app:no-feedback-sp}.
With aggregate-demand feedback, an opponent can respond to lower aggregate demand
in one round by bidding for fewer units in the next. A bidder can profit by
reducing her initial demand to induce such a response. Sincere bidding therefore
need not be a dominant strategy, in which case $M^{\rm SP}(G^{\rm A},\bs^{\rm A})$
is undefined.

\section{Conclusion}\label{sec:conclusion}

The extensive game form of a mechanism determines what an agent must distinguish to understand her incentives. We have measured one aspect of this requirement by the number of contingent comparisons needed to verify prescribed behavior. The resulting $N$-framing ex-post equilibria range from obvious ex-post equilibrium to ordinary ex-post equilibrium. A gradual revelation principle preserves the bound on these comparisons and makes it possible to compare implementations beyond a given list of auction formats. The same approach extends to dominant strategies when uncertainty includes arbitrary opponents' behavior.

Holding the Vickrey outcome rule fixed, each disclosure strictly reduces the number of cases needed to verify sincere bidding. The Ausubel auction without feedback, which announces only whether bidding continues, requires fewer cases than the sealed-bid Vickrey auction. Disclosing past aggregate demand reduces the number further.

For implementations of Vickrey rules in the unrestricted demand environment, the measure also separates the simplicity of a familiar auction from optimal design. The unrestricted minimum is $\lfloor L/2\rfloor\bar\theta+1$, attained by an auction that conditions the order and information available at type revelation on bidders' median marginal valuations. Under payoff non-bossiness, the minimum is $(L-1)\bar\theta+1$ and is attained by the Ausubel auction with aggregate-demand feedback under the tie-breaking rule of Section~\ref{sec:ausubel-no-feedback}. The cost of this restriction is therefore exactly $(\lceil L/2\rceil-1)\bar\theta$ additional comparisons. These results distinguish the information that simplifies an agent's incentive comparison from the freedom to influence other bidders when her own payoff no longer depends on that comparison.

Our measure captures the smallest number of cases needed within each worst-versus-best comparison between a prescribed strategy and a deviation, taking the largest requirement across such comparisons. It therefore measures one aspect of how simply ex-post optimality can be explained. Because the comparisons use terminal utilities, information about already secured payoffs can reduce the required number of cases. The dominant-strategy extension shows how this requirement changes when arbitrary opponents' behavior must also be considered. Relating this formal measure to participants' understanding and learning remains a question for further research.

\appendix

\section{Extensive Game Forms}\label{app:extensive}
We provide the formal definition of mechanisms, or extensive game forms. A game form is a profile $G=(H,P,(\calI_i)_{i\in\calN},g)$ with the following properties.
\begin{itemize}
\item $H$ is a set of finite sequences containing the empty sequence $h_\emptyset$. Every initial segment of a sequence in $H$ also belongs to $H$. Each $h\in H$ is a \emph{history}. A history $h$ is \emph{terminal} if there is no action $a$ such that $(h,a)\in H$. Let $Z$ be the set of terminal histories. For each $h\in H\setminus Z$, let $A(h)=\{a:(h,a)\in H\}$ be the set of actions available after $h$. Write $h'\prec h$ if $h'$ is a proper initial segment of $h$, and let $\preceq$ be the reflexive extension of $\prec$.
\item $P:H\setminus Z\to\calN$ is a \emph{player function} assigning each nonterminal history to the agent who takes the next action.
\item $\calI_i$ is a partition of $\{h\in H\setminus Z:P(h)=i\}$ such that $A(h)=A(h')$ whenever $h,h'\in I_i$ for some $I_i\in\calI_i$. We call $\calI_i$ an \emph{information partition}; a cell $I_i$ is an \emph{information set}. The notation $A(I_i)$ is therefore well defined. Write $I_i'\prec I_i$ if $h'\prec h$ for some $h'\in I_i'$ and $h\in I_i$. The notations $h\prec I_i$, $I_i\prec h$, and $I_i\prec I_j$ are defined similarly.
\item $g:Z\to X$ is an \emph{outcome function} assigning a social outcome to every terminal history.
\end{itemize}
Let $\psi_i(h)$ be agent $i$'s experience along $h$: the sequence of information sets she encountered and actions she took, in order of occurrence. A game form has \emph{perfect recall} if $\psi_i(h)=\psi_i(h')$ whenever $h,h'\in I_i$ for some $I_i\in\calI_i$. We restrict attention to game forms with perfect recall, finite depth, and no chance moves.

\section{Proof of Proposition~\ref{prop:gradual}}\label{app:gradual}
Fix a mechanism $G$ and a type-strategy profile $\bs$. We retain the histories reached by $\bs$ and restrict the original frames to the opponents' types compatible with the remaining information sets. For $s\in S^G$, define
\[
 \Path(s)=\{h\in H:h\preceq z^G(h_\emptyset,s)\}.
\]
Consider the reduced mechanism $\widehat{G}=(\widehat{H},\widehat{P},(\widehat{\calI}_i)_{i\in\calN},\widehat{g})$ defined by
\begin{align*}
 \widehat{H}&=\bigcup_{\theta\in\Theta}\Path(\bs(\theta)),\\
 \widehat{\calI}_i&=\{I_i\cap \widehat{H}:I_i\in\calI_i\}\setminus\{\varnothing\},\\
 \widehat{P}&=P|_{\widehat{H}\setminus \widehat{Z}},\qquad \widehat{g}=g|_{\widehat{Z}}.
\end{align*}
The terminal histories of $\widehat{G}$ satisfy $\widehat{Z}=Z\cap \widehat{H}$, since every retained history has a retained continuation to an original terminal history. We first verify that the reduced action sets are constant on each retained information set and that the mechanism is a gradual revelation mechanism.

\begin{withproof}{proof:lem:pruning}
\begin{lemma}\label{lem:pruning}
The reduced mechanism $\widehat{G}$ is a gradual revelation mechanism. It admits a sincere type-strategy profile $\widehat{\bs}$ that is outcome-equivalent to $\bs$.
\end{lemma}
\end{withproof}
\phantomsection\label{proof:lem:pruning}
\begin{proof}[Proof of Lemma~\ref{lem:pruning}]
For each agent $i$, let the correspondence $\Phi_i:\widehat{H}\twoheadrightarrow\Theta_i$ assign to each retained history the set of types of $i$ that can reach it under $\bs$,
\begin{equation}\label{eq:phi-pruning}
 \Phi_i(\widehat{h})=
 \left\{\theta_i\in\Theta_i:
 \widehat{h}\in\Path(\bs_i(\theta_i),\bs_{-i}(\theta_{-i}))
 \text{ for some }\theta_{-i}\in\Theta_{-i}\right\}.
\end{equation}
The set in \eqref{eq:phi-pruning} is nonempty at every retained history by construction and weakly decreases along each path. Moreover, $\Phi_i(h_\emptyset)=\Theta_i$, establishing condition~(i) of Definition~\ref{def:gradual}.

A profile reaches a fixed history if and only if, at every preceding decision node, the prescribed strategy of its moving agent chooses the action recorded in that history. These restrictions apply separately to each agent's type. Because the type space is a product, it follows that
\begin{equation}\label{eq:pruning-product}
 \{\theta\in\Theta:\widehat{h}\in\Path(\bs(\theta))\}
 =\prod_{i\in\calN}\Phi_i(\widehat{h})
 \qquad(\widehat{h}\in \widehat{H}).
\end{equation}
In particular, if $\widehat{P}(\widehat{h})=i$, then, for each retained action $a$,
\begin{equation}\label{eq:pruning-type-action}
{\color{black}
 \Phi_i(\widehat{h},a)
 =\{\theta_i\in\Phi_i(\widehat{h}):\bs_i(\theta_i)(I_i)=a\},
 \qquad \widehat{h}\in I_i.
}
\end{equation}
These sets are nonempty, pairwise disjoint, and have union $\Phi_i(\widehat{h})$. If the moving agent is $j\ne i$, a retained action $a$ is prescribed for some $\theta_j\in\Phi_j(\widehat h)$. By \eqref{eq:pruning-product}, this $\theta_j$ can reach $\widehat h$ together with any $\theta_i\in\Phi_i(\widehat h)$. Each such pair then reaches $(\widehat h,a)$, so $\Phi_i(\widehat h,a)=\Phi_i(\widehat h)$. This proves condition~(ii).

Let $\widehat{h},\widehat{h}'\in \widehat{I}_i$ for some retained information set. Perfect recall implies that the preceding information sets and recorded actions of agent $i$ are the same along these two histories. Consequently, the restrictions on her type are the same, and $\Phi_i(\widehat{h})=\Phi_i(\widehat{h}')$. Since her prescribed action depends on the information set rather than on its particular history, \eqref{eq:pruning-type-action} also gives $\Phi_i(\widehat{h},a)=\Phi_i(\widehat{h}',a)$ for every retained action $a$. In addition, the set of retained actions at either history is
\[
 \{\bs_i(\theta_i)(I_i):\theta_i\in\Phi_i(\widehat{h})\}.
\]
Thus, action sets are constant on retained information sets, so $\widehat{G}$ is a well-defined game form. It inherits perfect recall and finite depth from $G$, and condition~(iii) is established.

For $\widehat{I}_i=I_i\cap \widehat{H}$, define
\[
 \widehat{\bs}_i(\theta_i)(\widehat{I}_i)
 =\bs_i(\theta_i)(I_i)
 \quad\text{if }\theta_i\in\Phi_i(\widehat{I}_i).
\]
The action on the right is retained. When $\theta_i\notin\Phi_i(\widehat{I}_i)$, complete $\widehat{\bs}_i(\theta_i)$ by choosing any admissible action. By condition~(ii), an agent who follows $\widehat{\bs}_i(\theta_i)$ always keeps her type in the current set $\Phi_i$, regardless of the admissible actions of other agents. In particular, when all agents follow $\widehat{\bs}(\theta)$, play follows the original path under $\bs(\theta)$. Hence $\widehat{\bs}$ is sincere and outcome-equivalent to $\bs$.
\end{proof}

\begin{proof}[Proof of Proposition~\ref{prop:gradual}]
Suppose that $(G,\bs)$ $\XP^N$-implements $f$, and let $(\widehat{G},\widehat{\bs})$ be the pair in Lemma~\ref{lem:pruning}. Outcome equivalence gives
\[
 f(\theta)=\widehat{g}\bigl(z^{\widehat{G}}(h_\emptyset,\widehat{\bs}(\theta))\bigr)
 \quad\text{for every }\theta\in\Theta.
\]
It remains to show that $\widehat{\bs}\in\XP^N(\widehat{G})$.

Extend any deviation $\widehat{s}_i'\in S_i^{\widehat{G}}$ to a strategy $s_i'\in S_i^G$ by assigning its action at $\widehat{I}_i=I_i\cap \widehat{H}$ to the original information set $I_i$, and choosing arbitrary admissible actions at information sets disjoint from $\widehat{H}$. Follow the play in $\widehat{G}$ against any $\widehat{\bs}_{-i}(\theta_{-i})$. Each sincere opponent $j\ne i$ retains her actual type in $\Phi_j$: agent $i$'s actions do not change $\Phi_j$, and agent $j$'s prescribed action retains $\theta_j$. At every information set visited by opponent $j$, her prescribed action in $\widehat G$ therefore equals her prescribed action in $G$. At every information set visited by $i$, the extension $s_i'$ agrees with $\widehat s_i'$ by construction. Play thus follows the same history in both games. When $i$ follows her prescribed strategy, her own type also remains in $\Phi_i$, and her prescribed actions likewise agree. For every $\theta\in\Theta$, the two terminal-history equalities are
\begin{equation}\label{eq:pruning-terminal-histories}
\begin{aligned}
 z^{\widehat G}(h_\emptyset,\widehat{\bs}(\theta))
   &=z^G(h_\emptyset,\bs(\theta)),\\
 z^{\widehat G}(h_\emptyset,\widehat s_i',\widehat{\bs}_{-i}(\theta_{-i}))
   &=z^G(h_\emptyset,s_i',\bs_{-i}(\theta_{-i})).
\end{aligned}
\end{equation}
For either common terminal history $z$, $\widehat g(z)=g(z)$ because $\widehat g$ is the restriction of $g$ to $\widehat Z$. Thus the payoff to type $\theta_i$ is the same in both games, under each of the two strategies.

Fix $i$, $\theta_i$, $\widehat{s}_i'$, and
\[
 \widehat{I}_i=I_i\cap \widehat{H}\in
 \alpha(\widehat{\bs}_i(\theta_i),\widehat{s}_i')
\]
with $\tilde{\Theta}_{-i}(\widehat{I}_i,\widehat{\bs}_{-i})\ne\varnothing$. By Lemma~\ref{lem:pruning}, following $\widehat{\bs}_i(\theta_i)$ keeps $\theta_i$ in $\Phi_i$ at every history that $i$ can reach. Since $\widehat I_i$ is reachable under that strategy, $\theta_i\in\Phi_i(\widehat I_i)$. Therefore the sincere action at this information set equals the original sincere action. Extending the strategies witnessing reachability in the definition of an earliest point of departure shows that
\[
 I_i\in\alpha(\bs_i(\theta_i),s_i').
\]
For each $\theta_{-i}$ compatible with $\widehat I_i$, some strategy of $i$ reaches $\widehat I_i$ against $\widehat{\bs}_{-i}(\theta_{-i})$. Its extension to $G$ visits the same history by \eqref{eq:pruning-terminal-histories}, so it reaches $I_i$ against $\bs_{-i}(\theta_{-i})$. By \eqref{eq:compatible-types},
\[
 \tilde{\Theta}_{-i}(\widehat{I}_i,\widehat{\bs}_{-i})
 \subseteq \tilde{\Theta}_{-i}(I_i,\bs_{-i}).
\]

Because $\bs\in\XP^N(G)$, there is a frame $\calT$ of $\tilde{\Theta}_{-i}(I_i,\bs_{-i})$, with at most $N$ cells, satisfying
\[
 \min_{\theta_{-i}\in T}
 u_i^G(h_\emptyset,\bs_i(\theta_i),\bs_{-i}(\theta_{-i}),\theta_i)
 \ge
 \max_{\theta_{-i}\in T}
 u_i^G(h_\emptyset,s_i',\bs_{-i}(\theta_{-i}),\theta_i)
 \quad(T\in\calT).
\]
Intersect its cells with $\tilde{\Theta}_{-i}(\widehat{I}_i,\widehat{\bs}_{-i})$ and discard empty intersections. This gives a frame $\widehat{\calT}$ with at most $N$ cells. For each $\widehat{T}\in\widehat{\calT}$, take its original cell $T\in\calT$. Restriction to $\widehat{T}\subseteq T$ weakly increases the minimum on the left and weakly decreases the maximum on the right. By \eqref{eq:pruning-terminal-histories} and $\widehat g=g|_{\widehat Z}$, we may substitute the reduced-game payoffs for the original-game payoffs on each side. Therefore,
\begin{align*}
 &\min_{\theta_{-i}\in \widehat{T}}
 u_i^{\widehat{G}}(h_\emptyset,\widehat{\bs}_i(\theta_i),\widehat{\bs}_{-i}(\theta_{-i}),\theta_i)\\
 &\hspace{12mm}\ge
 \max_{\theta_{-i}\in \widehat{T}}
 u_i^{\widehat{G}}(h_\emptyset,\widehat{s}_i',\widehat{\bs}_{-i}(\theta_{-i}),\theta_i).
\end{align*}
Thus $\widehat{\bs}\in\XP^N(\widehat{G})$, as required.
\end{proof}

\section{Proofs of Lemmas~\ref{prop:vickrey}, \ref{prop:ausubel-no-feedback}, and~\ref{prop:ausubel}}\label{app:benchmark-proofs}
Throughout this appendix, write
$\bar\theta_i^L=(\bar\theta,\ldots,\bar\theta)\in\Theta_i$ and
$\0_i=(0,\ldots,0)\in\Theta_i$.

\subsection{Preparatory lemmas on frame size}\label{app:frame-bounds}

\begin{withproof}{proof:lem:equalpayoffs}
\begin{lemma}\label{lem:equalpayoffs}
For any mechanism $G$, $\bs\in\XP(G)$, $i\in\calN$,
$\theta_i\in\Theta_i$, $s_i'\in S_i^G$, and
$I_i\in\alpha(\bs_i(\theta_i),s_i')$,
\begin{equation}\label{eq:equalpayoff-bound}
\begin{split}
 M^{\rm XP}(G,\bs)\ \geq\
 \Bigl|\bigl\{r\in\R:
 &\ \exists\theta_{-i}\in\tilde{\Theta}_{-i}(I_i,\bs_{-i}),\\[-2pt]
 &u_i^G(h_\emptyset,\bs_i(\theta_i),\bs_{-i}(\theta_{-i}),\theta_i)
 =u_i^G(h_\emptyset,s_i',\bs_{-i}(\theta_{-i}),\theta_i)=r
 \bigr\}\Bigr|.
\end{split}
\end{equation}
\end{lemma}
\end{withproof}
\phantomsection\label{proof:lem:equalpayoffs}
\begin{proof}[Proof of Lemma~\ref{lem:equalpayoffs}]
Take two payoff levels $r>r'$ from the set in \eqref{eq:equalpayoff-bound}. By its definition, we can choose a compatible opponents' type profile $\theta_{-i}^r$ at which both the prescribed strategy and the deviation yield $r$, and another profile $\theta_{-i}^{r'}$ at which both yield $r'$. Then
\[
 u_i^G(h_\emptyset,s_i',\bs_{-i}(\theta_{-i}^r),\theta_i)
 =r>r'
 =u_i^G(h_\emptyset,\bs_i(\theta_i),
                  \bs_{-i}(\theta_{-i}^{r'}),\theta_i).
\]
Consequently, no cell containing both $\theta_{-i}^r$ and
$\theta_{-i}^{r'}$ can satisfy \eqref{eq:framing}. The best payoff from deviation in that cell
exceeds the worst payoff from the prescribed strategy. Each distinct
value therefore requires a separate cell. This proves
\eqref{eq:equalpayoff-bound}.
\end{proof}

\begin{withproof}{proof:lem:truthrange}
\begin{lemma}\label{lem:truthrange}
Consider any $G$, $\bs\in\XP(G)$, $i\in\calN$,
$\theta_i\in\Theta_i$, $s_i'\in S_i^G$, and
$I_i\in\alpha(\bs_i(\theta_i),s_i')$ such that
$\tilde{\Theta}_{-i}(I_i,\bs_{-i})\ne\varnothing$.
There exists a frame $\calT$ verifying the prescribed strategy
against $s_i'$ at $I_i$, with at most
\[
 \left|\left\{
 u_i^G(h_\emptyset,\bs_i(\theta_i),\bs_{-i}(\theta_{-i}),\theta_i):
 \theta_{-i}\in\tilde{\Theta}_{-i}(I_i,\bs_{-i})
 \right\}\right|
\]
cells.
\end{lemma}
\end{withproof}
\phantomsection\label{proof:lem:truthrange}
\begin{proof}[Proof of Lemma~\ref{lem:truthrange}]
For each payoff $r$ in the set
\[
 \left\{u_i^G(h_\emptyset,\bs_i(\theta_i),\bs_{-i}(\theta_{-i}),\theta_i):
 \theta_{-i}\in\tilde{\Theta}_{-i}(I_i,\bs_{-i})\right\},
\]
define
\[
 T_r=\left\{\theta_{-i}\in\tilde{\Theta}_{-i}(I_i,\bs_{-i}):
 u_i^G(h_\emptyset,\bs_i(\theta_i),\bs_{-i}(\theta_{-i}),\theta_i)=r
 \right\}.
\]
These sets form a partition with the stated number of cells. Since
$\bs\in\XP(G)$, every $\theta_{-i}\in T_r$ satisfies
\[
 r=u_i^G(h_\emptyset,\bs_i(\theta_i),\bs_{-i}(\theta_{-i}),\theta_i)
 \geq u_i^G(h_\emptyset,s_i',\bs_{-i}(\theta_{-i}),\theta_i).
\]
Hence the minimum prescribed payoff on $T_r$ is weakly greater than
the maximum deviation payoff on $T_r$, as required.
\end{proof}

\begin{withproof}{proof:lem:devrange}
\begin{lemma}\label{lem:devrange}
Consider any $G$, $\bs\in\XP(G)$, $i\in\calN$,
$\theta_i\in\Theta_i$, $s_i'\in S_i^G$, and
$I_i\in\alpha(\bs_i(\theta_i),s_i')$ such that
$\tilde{\Theta}_{-i}(I_i,\bs_{-i})\ne\varnothing$. Let
\begin{align*}
 r_0&=\min_{\theta_{-i}\in\tilde{\Theta}_{-i}(I_i,\bs_{-i})}
 u_i^G(h_\emptyset,\bs_i(\theta_i),\bs_{-i}(\theta_{-i}),\theta_i),\\
 U_i&=\left\{
 u_i^G(h_\emptyset,s_i',\bs_{-i}(\theta_{-i}),\theta_i):
 \theta_{-i}\in\tilde{\Theta}_{-i}(I_i,\bs_{-i})
 \right\}.
\end{align*}
There exists a frame verifying the prescribed strategy against $s_i'$
at $I_i$ with at most $|(U_i\cap(r_0,\infty))\cup\{r_0\}|$ cells.
\end{lemma}
\end{withproof}
\phantomsection\label{proof:lem:devrange}
\begin{proof}[Proof of Lemma~\ref{lem:devrange}]
Let $T_{r_0}$ contain exactly the compatible opponents' types for which
the deviation payoff is at most $r_0$. For each
$r\in U_i\cap(r_0,\infty)$, let $T_r$ contain exactly the compatible
opponents' types for which the deviation payoff equals $r$. Omitting
an empty $T_{r_0}$ if necessary, these sets form a partition with at
most the stated number of cells.

The prescribed strategy yields at least $r_0$ against every compatible opponents' type profile, because $r_0$ is its minimum payoff over all such profiles. By the definition of $T_{r_0}$, the deviation yields at most $r_0$ throughout that cell. On each other cell $T_r$, the deviation yields exactly $r$ at every profile, and ex-post optimality gives the prescribed strategy at least $r$ at each of those profiles. Thus every nonempty cell satisfies \eqref{eq:framing}.
\end{proof}

\subsection{Proof of Lemma~\ref{prop:vickrey}}\label{app:proof-vickrey}
\begin{proof}
First, we show that $M^{\rm XP}(G^{\rm V},\bs^{\rm V})\leq L\bar\theta+1$.
Take any $i\in\calN$ and $\theta_i\in\Theta_i$. Since the game is
simultaneous, agent $i$ has a single information set $I_i$, with
$\tilde{\Theta}_{-i}(I_i,\bs_{-i}^{\rm V})=\Theta_{-i}$. Sincere bidding
implements a Vickrey rule, and therefore
\[
 u_i^{G^{\rm V}}(h_\emptyset,\bs_i^{\rm V}(\theta_i),
                  \bs_{-i}^{\rm V}(\theta_{-i}),\theta_i)
 \in\{0,\ldots,L\bar\theta\}
 \quad\text{for every }\theta_{-i}\in\Theta_{-i}.
\]
Lemma~\ref{lem:truthrange} gives the desired upper bound.

For the converse, let $i$ be the first bidder in the extensive-form
representation and fix $j\ne i$. The initial information set of $i$
is $\{h_\emptyset\}$. Consider the true type $\bar\theta_i^L$ and the
deviation that reports $\theta_i'=(\bar\theta,\ldots,\bar\theta,\bar\theta-1)$.
For every $r\in\{0,\ldots,L\bar\theta\}$, define a type
$\theta_j^r\in\Theta_j$ by
\[
 \theta_j^r=\begin{cases}
 (\bar\theta,\ldots,\bar\theta),&r=0,\\
 (\bar\theta-2,1,0,\ldots,0),&r=(L-1)\bar\theta+1,\\
 (\underbrace{\bar\theta,\ldots,\bar\theta}_{L-\ell\text{ entries}},
  \ell\bar\theta-r,
  \underbrace{0,\ldots,0}_{\ell-1\text{ entries}}),&\text{otherwise},
 \end{cases}
\]
where, in the last case, $\ell\in\{1,\ldots,L\}$ is determined by
$(\ell-1)\bar\theta<r\leq\ell\bar\theta$. The special case is admissible
because $L\geq2$ and $\bar\theta\geq3$. Every vector is nonincreasing
and satisfies
$\sum_{k=1}^L\theta_{jk}^r=L\bar\theta-r$.

Set all other opponents' types equal to zero. If $r\leq(L-1)\bar\theta$,
then $\theta_{j1}^r=\bar\theta$. Under either report, the efficient total
reported value is $L\bar\theta$. Under the lower report, bidder $i$
receives at most $L-1$ units, on each of which her reported and true
values coincide. The Vickrey payment formula therefore gives utility
$L\bar\theta-\sum_{k=1}^{L}\theta_{jk}^r=r$ under both reports. At $r=0$, in particular, both reports give bidder $i$ zero utility. If
$r>(L-1)\bar\theta$, the construction instead gives
$\theta_{j1}^r\leq\bar\theta-2$. Bidder $i$ then receives all $L$ units
under either report and pays $\sum_{k=1}^{L}\theta_{jk}^r$, again obtaining
utility $r$. In particular,
\begin{align*}
 &u_i^{G^{\rm V}}(h_\emptyset,\bs_i^{\rm V}(\bar\theta_i^L),
       \bs_j^{\rm V}(\theta_j^r),\bs_{-i,j}^{\rm V}(\0_{-i,j}),\bar\theta_i^L)\\
 &\qquad=
 u_i^{G^{\rm V}}(h_\emptyset,\bs_i^{\rm V}(\theta_i'),
       \bs_j^{\rm V}(\theta_j^r),\bs_{-i,j}^{\rm V}(\0_{-i,j}),\bar\theta_i^L)
 =r.
\end{align*}
Both reports depart at $\{h_\emptyset\}$, where all these opponents'
types are possible. Lemma~\ref{lem:equalpayoffs} yields
$M^{\rm XP}(G^{\rm V},\bs^{\rm V})\geq L\bar\theta+1$.
\end{proof}

\subsection{Proof of Lemma~\ref{prop:ausubel-no-feedback}}\label{app:proof-no-feedback}
\begin{proof}
Write $G=G^{\rm A^0}$ and $\bs=\bs^{\rm A^0}$. Step~1 shows that choosing a strategy in $G$ amounts to reporting a type in the Vickrey auction for $f^*$, and Step~2 shows that $f^*$ is a Vickrey rule. Together they imply that sincere bidding is a dominant strategy, as stated in Section~\ref{sec:ausubel-no-feedback}. Steps~3 and~4 prove the upper and the lower bound.

\emph{Step 1: strategies and reports.} Fix a bidder $j$ and a strategy $s_j\in S_j^G$. Define her demand schedule $(y_j^p)_{p=0}^{T}$ recursively by
\[
 y_j^p=s_j(I_j^p)\quad\text{for }p<T,
 \qquad y_j^T=0,
\]
where $I_j^p$ is the information set of $j$ in round $p$ with own past bids $(y_j^0,\ldots,y_j^{p-1})$. This information set exists for every $p<T$: it contains the histories in which one opponent bids $L$ and another bids $1$ in every earlier round. The schedule satisfies $L\ge y_j^0\ge\cdots\ge y_j^T=0$. Because $I_j^p$ depends only on $j$'s own past bids, bidder $j$ bids $y_j^p$ in every round $p$ that is reached when she follows $s_j$, whatever the other bidders do. Define $\theta_j'=(\theta'_{j1},\ldots,\theta'_{jL})$ by
\[
 \theta'_{j\ell}=\min\{p\in\{0,\ldots,T\}:y_j^p<\ell\},
 \qquad \ell=1,\ldots,L.
\]
Then $\theta'_{j1}\ge\cdots\ge\theta'_{jL}$, so $\theta_j'\in\Theta_j$. Since the schedule is nonincreasing, $\theta'_{j\ell}>p$ if and only if $y_j^p\ge\ell$. Hence
\[
 Q(p;\theta_j')=y_j^p\qquad\text{for every }p\in\{0,\ldots,T\}.
\]
The sincere strategy $\bs_j(\theta_j')$ therefore bids $\min\{y_j^{p-1},Q(p;\theta_j')\}=y_j^p$ in every round $p$ reached, exactly as $s_j$ does. Now take any strategy profile $s\in S^G$ and let $\theta'=(\theta_j')_{j\in\calN}$ be defined from $s$ in this way. The profiles $s$ and $\bs(\theta')$ generate the same bids in every round reached. By the definition of $f^*$ in Section~\ref{sec:ausubel-no-feedback},
\[
 z^G(h_\emptyset,s)=z^G(h_\emptyset,\bs(\theta')),
 \qquad
 g\bigl(z^G(h_\emptyset,s)\bigr)=f^*(\theta').
\]
Each $\theta_j'$ depends only on $s_j$. Conversely, for every $\theta_j\in\Theta_j$, the schedule of $\bs_j(\theta_j)$ is $y_j^p=Q(p;\theta_j)$, and the type defined from this schedule is $\theta_j$ itself, because $Q(p;\theta_j)<\ell$ if and only if $\theta_{j\ell}\le p$.

\emph{Step 2: $f^*$ is a Vickrey rule.}
Retained and submitted demands coincide
in every round that ends in continuation. To see this, note that
$d_j^q\le d_j^{q-1}$ for every bidder $j$ at every round $q$ reached:
$y_j^q\le y_j^{q-1}\le d_j^{q-1}$ and $C_j^{q-1}\le d_j^{q-1}$.
The latter inequality follows from excess demand at $q-1$ and
\eqref{eq:ausubel-clinch} when $q\ge1$, and from initialization when $q=0$.
If $d_j^q>y_j^q$, then $q\ge1$ and $d_j^q=C_j^{q-1}>0$, so
\[
 \sum_{k} d_{k}^q
 \le C_j^{q-1}+\sum_{k\ne j}d_{k}^{q-1}=L.
\]
Such a round must clear.

Now fix $\theta'\in\Theta$ and let every bidder $j$ follow $\bs_j(\theta_j')$, so that $y_j^q=Q(q;\theta_j')$ in every round $q$ reached. Let $t$ be the price at which the clock stops. By the preceding paragraph, $d_j^q=Q(q;\theta_j')$ for every $q<t$, and $d_j^t\ge Q(t;\theta_j')$. If $t=0$, case~1 of Section~\ref{sec:ausubel-no-feedback} gives $y_j^*=d_j^0=Q(0;\theta_j')$ for every $j$, so exactly the units with positive values are assigned. If $t\ge1$, cases~1 and~2 give
\[
 \sum_{j}y_j^*=L,\qquad
 Q(t;\theta_j')\le y_j^*\le Q(t-1;\theta_j')\quad\text{for every }j.
\]
Thus every unit with value above $t$ is assigned, every assigned unit has value at least $t$, and all $L$ objects are assigned. In both cases the assignment $y^*$ is efficient at $\theta'$.

For the payments, fix a bidder $i$ and a unit $\ell\le y_i^*$. At every round $q<t$, \eqref{eq:ausubel-clinch} and $d_j^q=Q(q;\theta_j')$ give
\[
 C_i^q\ge\ell
 \quad\Longleftrightarrow\quad
 \sum_{j\ne i}Q(q;\theta'_j)\le L-\ell
 \quad\Longleftrightarrow\quad
 \theta'_{-i}[L+1-\ell]\le q.
\]
At the final round $t$, $C_i^t=y_i^*\ge\ell$ and $\sum_{j\ne i}Q(t;\theta_j')\le\sum_{j\ne i}y_j^*\le L-\ell$, so $\theta'_{-i}[L+1-\ell]\le t$. Therefore $\min\{q\le t:C_i^q\ge\ell\}=\theta'_{-i}[L+1-\ell]$. Since $C_i^q$ is nondecreasing in $q$, \eqref{eq:ausubel-payment} gives
\[
 p_i^*=\sum_{q=0}^{t}q\,c_i^q
 =\sum_{\ell=1}^{y_i^*}\min\{q\le t:C_i^q\ge\ell\}
 =\sum_{\ell=1}^{y_i^*}\theta'_{-i}[L+1-\ell],
\]
which is \eqref{eq:vickrey-payment}. Hence $f^*$ is a Vickrey rule. This step uses only the bounds in \eqref{eq:ausubel-rationing}, so it holds for every tie-breaking rule.

Steps~1 and~2 imply that sincere bidding is a dominant strategy. Fix $i$, $\theta_i$, $s_i'\in S_i^G$, and $s_{-i}\in S_{-i}^G$, and let $\theta_i'$ and $\theta_{-i}'$ be the types defined from $s_i'$ and $s_{-i}$ in Step~1. Then
\[
 u_i^G(h_\emptyset,s_i',s_{-i},\theta_i)
 =u_i\bigl(f^*(\theta_i',\theta_{-i}'),\theta_i\bigr)
 \le u_i\bigl(f^*(\theta_i,\theta_{-i}'),\theta_i\bigr)
 =u_i^G(h_\emptyset,\bs_i(\theta_i),s_{-i},\theta_i),
\]
where the inequality holds because truthful reporting is optimal under a Vickrey rule.

\emph{Step 3: upper bound.} Fix a bidder $i$, a type $\theta_i$, a deviation
$s_i'$, and an earliest point of departure $I_i^t\in\alpha(\bs_i(\theta_i),s_i')$ with $\tilde{\Theta}_{-i}(I_i^t,\bs_{-i})\ne\varnothing$. Let $\theta_i'$ be the type defined from $s_i'$ in Step~1. By Steps~1 and~2, for every $\theta_{-i}\in\Theta_{-i}$ the outcome is $f^*(\theta_i,\theta_{-i})$ under $\bs_i(\theta_i)$ and $f^*(\theta_i',\theta_{-i})$ under $s_i'$.
Both strategies submit the same bids $y_i^0,\ldots,y_i^{t-1}$ in the rounds before $t$ and different bids in round $t$. First
suppose $t\ge1$. Round $t-1$ ended in continuation, so $\sum_j d_j^{t-1}>L$, where $d_i^{t-1}=y_i^{t-1}$ and $d_j^{t-1}=Q(t-1;\theta_j)$ for $j\ne i$ by Step~2. Consequently, every compatible opponents'
profile at $I_i^t$ satisfies
\[
 \sum_{j\ne i}Q(t-1;\theta_j)>L-y_i^{t-1}\ge0,
 \qquad \theta_{-i}[1]\ge t.
\]
The inequality $\theta_{-i}[1]\ge t$ holds because some $j\ne i$ has $Q(t-1;\theta_j)\ge1$, that is, $\theta_{j1}>t-1$, and values are integers. It also holds at $t=0$, because values are nonnegative.

If $Q(t;\theta_i)<L$, then $\theta_{iL}\le t$. A sincere bidder who
wins at most $L-1$ units earns at most $(L-1)\bar\theta$. If she wins
all $L$, the payment for the last unit in \eqref{eq:vickrey-payment} is
$\theta_{-i}[1]$, so its contribution to her utility is
$\theta_{iL}-\theta_{-i}[1]\le0$. In either event, sincere utility is an
integer in $\{0,\ldots,(L-1)\bar\theta\}$. Lemma~\ref{lem:truthrange}
therefore gives at most $(L-1)\bar\theta+1$ cells.

If $Q(t;\theta_i)=L$, then $s_i'(I_i^t)<L$, and the schedule of $s_i'$ defined in Step~1 satisfies $y_i^p=L$ for every $p<t$ and $y_i^t<L$. Hence $\theta_{iL}'=t$ and $Q(t;\theta_i')\le L-1$. At $t=0$, the bounds on $y^*$ in Step~2 give $y_i^*\le Q(0;\theta_i')\le L-1$ under $s_i'$, at whatever price the clock stops. Now suppose $t\ge1$. If $y_i^*=L$ under $s_i'$, efficiency of $f^*(\theta_i',\theta_{-i})$ requires $\theta_{-i}[1]\le\theta_{iL}'=t$. The display above gives the reverse inequality, so $\theta_{-i}[1]=t$. In that event
\eqref{eq:vickrey-payment} gives
\[
 t=\theta_{-i}[1]\le p_i^*=\sum_{\ell=1}^L\theta_{-i}[\ell]\le Lt.
\]
If $y_i^*\le L-1$ under $s_i'$, deviation utility is at most
$(L-1)\bar\theta$. Every deviation payoff above this level must therefore
be an integer in
\[
 \left[\sum_{\ell=1}^L\theta_{i\ell}-Lt,\;
              \sum_{\ell=1}^L\theta_{i\ell}-t\right]
       \cap \bigl((L-1)\bar\theta,\,L\bar\theta-t\bigr].
\]
The first interval contains $(L-1)t+1$ integers, and the second contains $\bar\theta-t$. Thus the number of possible deviation payoffs above $(L-1)\bar\theta$ is bounded by
\[
 \min\{(L-1)t+1,\ \bar\theta-t\}
 \ \le\ \bar\theta-\lceil(\bar\theta-1)/L\rceil .
\]
To see the inequality, when
$t\ge\lceil(\bar\theta-1)/L\rceil$, the second count gives this bound.
For $1\le t<\lceil(\bar\theta-1)/L\rceil$, use
$L(\lceil(\bar\theta-1)/L\rceil-1)\le\bar\theta-2$ to obtain
\[
 (L-1)t+1\le (L-1)\bigl(\lceil(\bar\theta-1)/L\rceil-1\bigr)+1
 \le \bar\theta-\lceil(\bar\theta-1)/L\rceil.
\]
Sincere utility is nonnegative. Lemma~\ref{lem:devrange} allows a
single cell for all deviation payoffs at or below the minimum sincere
payoff, and at most one cell for each larger deviation payoff. There are
at most $(L-1)\bar\theta$ positive levels up to $(L-1)\bar\theta$.
Including the low-payoff cell and the higher levels, the number of cells is at most
\[
 1+(L-1)\bar\theta+\bigl(\bar\theta-\lceil(\bar\theta-1)/L\rceil\bigr)
 =L\bar\theta+1-\lceil(\bar\theta-1)/L\rceil .
\]
This also covers $t=0$, where there are no higher levels.

\emph{Step 4: lower bound.} Fix $t=\lceil(\bar\theta-1)/L\rceil$ and consider bidders~1 and~2, who are adjacent in the cyclic order of Section~\ref{sec:ausubel-no-feedback}.
Bidder~1 has type $\bar\theta_1^L$ and deviates to $s_1'=\bs_1(\theta_1')$ with
$\theta_1'=(\bar\theta,\ldots,\bar\theta,t)$. Since $1\le t<\bar\theta$, the
strategies demand $L$ at every earlier price and first differ at $t$,
where they demand $L$ and $L-1$. Give every rival other than bidder~2
zero values. For each integer $r\in\{0,\ldots,L\bar\theta-t\}$ we choose
a type $\theta_2^r$ with
\[
 \sum_{\ell=1}^L\theta_{2\ell}^r=L\bar\theta-r,
 \qquad \theta_{21}^r=
 \begin{cases}
 \bar\theta,&0\le r\le(L-1)\bar\theta,\\
 t,&(L-1)\bar\theta<r\le L\bar\theta-t.
 \end{cases}
\]
In the first range the prescribed sum is between $\bar\theta$ and
$L\bar\theta$. In the second it satisfies
$t\le L\bar\theta-r\le\bar\theta-1\le Lt$. In either range, fix the
first entry as shown and distribute the remaining sum in decreasing
order, filling each entry up to the first. Every such profile reaches round $t$ under both strategies of bidder~1: for every $q\le t-1$, $d_1^q=L$ and $d_2^q\ge Q(q;\theta_2^r)\ge1$ because $\theta_{21}^r\ge t$, so $\sum_j d_j^q>L$. All these profiles reach the information set $I_1^t$ of bidder~1 with own past bids $(L,\ldots,L)$, and $I_1^t\in\alpha(\bs_1(\bar\theta_1^L),s_1')$.

In the first range the highest rival value is $\bar\theta$. The
maximum total reported value under either report is $L\bar\theta$.
Under the deviation bidder~1 wins at most $L-1$ units, each reported
at its true value. Hence, as in Appendix~\ref{app:proof-vickrey},
\eqref{eq:vickrey-payment} gives the same true utility under both reports,
$L\bar\theta-\sum_{\ell=1}^L\theta_{2\ell}^r=r$.

In the second range $\theta_{21}^r=t<\bar\theta$, so $y_1^*=L$ under $\bs_1(\bar\theta_1^L)$ by efficiency. Under $s_1'$, \eqref{eq:ausubel-clinch} gives $C_2^{t-1}=0$ because $d_1^{t-1}=L$, and $C_1^{t-1}\le L-1$ because $d_2^{t-1}\ge1$. In round $t$ the submitted demands are $Q(t;\theta_1')=L-1$ and $Q(t;\theta_2^r)=0$. The retained quantities
therefore satisfy
\[
 d_1^{t-1}=L,\quad d_1^t=L-1,\qquad
 d_2^{t-1}\ge1,\quad d_2^t=0,\qquad
 d_j^{t-1}=d_j^t=0\quad(j\ne1,2).
\]
Hence $\sum_j d_j^t=L-1$, and the clock stops at $t$ in case~2 with one unit left to assign. Since $n\ge3$ and $d_3^{t-1}=0<L$, the tie-breaking rule visits the bidders in the cyclic order that starts at $m^+$. Here $m=3$, because $d_1^{t-1}=L$, $d_2^{t-1}\ge1$, and $d_j^{t-1}=0$ for every $j\ne1,2$. Only bidders~1 and~2 have $d_j^{t-1}-d_j^t>0$, and the cyclic order that starts at $m^+$ visits bidder~1 before bidder~2, because $2=1^+$ and $m\ne1$. Hence $y_1^*=d_1^t+\min\{1,d_1^{t-1}-d_1^t\}=L$, and bidder~1 wins all $L$ units under both strategies. In either case she pays
$\sum_{\ell=1}^L\theta_{2\ell}^r=L\bar\theta-r$ and earns $r$.
Thus each of the $L\bar\theta-t+1$ distinct payoff levels occurs under
both strategies at the same opponents' profile and the same earliest
point of departure. Putting two such profiles in one cell would compare the lower
sincere payoff with the higher deviation payoff. Lemma~\ref{lem:equalpayoffs}
gives $M^{\rm XP}(G^{\rm A^0},\bs^{\rm A^0})\ge L\bar\theta-t+1$,
which is the upper bound proved above.
\end{proof}

\emph{Remark on other tie-breaking rules.} Steps~1--3 use only the bounds in \eqref{eq:ausubel-rationing}. Hence, for every tie-breaking rule, sincere bidding is a dominant strategy in $G^{\rm A^0}$, it implements a Vickrey rule, and $M^{\rm XP}(G^{\rm A^0},\bs^{\rm A^0})\le L\bar\theta+1-\lceil(\bar\theta-1)/L\rceil$. For every tie-breaking rule we also have $M^{\rm XP}(G^{\rm A^0},\bs^{\rm A^0})\ge(L-1)\bar\theta+1$. To see this, take $\bar\theta_1^L$, $\theta_1'=(\bar\theta,\ldots,\bar\theta,0)$, and the types $\theta_2^r$ with $r\in\{0,\ldots,(L-1)\bar\theta\}$ defined in Appendix~\ref{app:proof-vickrey}. The strategies $\bs_1^{\rm A^0}(\bar\theta_1^L)$ and $\bs_1^{\rm A^0}(\theta_1')$ depart at $\{h_\emptyset\}$. Because $\theta_{21}^r=\bar\theta$, both give bidder~1 utility $r$ against $(\theta_2^r,\0_{-1,2})$ under every Vickrey rule, as in Appendix~\ref{app:proof-vickrey}. Lemma~\ref{lem:equalpayoffs} then gives the bound.

The lower bound $(L-1)\bar\theta+1$ is attained by any tie-breaking rule that maximizes the number of bidders $k$ with $y_k^*\ge1$ among the assignments satisfying \eqref{eq:ausubel-rationing}. In Step~3, the number of cells can exceed $(L-1)\bar\theta+1$ only if $Q(t;\theta_i)=L$, $t\ge1$, and $y_i^*=L$ under $s_i'$ at some compatible opponents' type profile. Suppose that $y_i^*=L$. Some opponent $k$ has $d_k^{t-1}\ge1$, because $\sum_j d_j^{t-1}>L$. Hence $C_i^{t-1}\le L-1$ by \eqref{eq:ausubel-clinch}, and $d_i^t\le L-1$ because $s_i'$ bids fewer than $L$ units at $t$. Since $y_i^*\le d_i^t$ whenever the clock continues after $t$ or stops at $t$ in case~1 of Section~\ref{sec:ausubel-no-feedback}, the clock stops at $t$ in case~2, and $y_j^*=0$ for every $j\ne i$. The assignment that gives $L-1$ units to $i$ and one unit to $k$ also satisfies \eqref{eq:ausubel-rationing}, and two bidders receive positive quantities under it, which contradicts the definition of the rule. Hence $y_i^*\le L-1$, every payoff from $s_i'$ is at most $(L-1)\bar\theta$, and Lemma~\ref{lem:devrange} gives a frame with at most $(L-1)\bar\theta+1$ cells.

\subsection{Proof of Lemma~\ref{prop:ausubel}}\label{app:proof-feedback}
\begin{proof}
As in Appendix~\ref{app:proof-vickrey}, let bidder $1$ move
first in the extensive-form representation. Consider
$\bar\theta_1^L$ and $\theta_1'=(\bar\theta,\ldots,\bar\theta,0)$.
For each $r\in\{0,\ldots,(L-1)\bar\theta\}$, take the type
$\theta_2^r$ from Appendix~\ref{app:proof-vickrey}. It has first marginal value
$\bar\theta$ and total value $L\bar\theta-r$. Since sincere bidding
implements a Vickrey rule, the same calculation gives
\begin{align*}
 &u_1^{G^{\rm A}}(h_\emptyset,\bs_1^{\rm A}(\bar\theta_1^L),
       \bs_2^{\rm A}(\theta_2^r),\bs_{-1,2}^{\rm A}(\0_{-1,2}),\bar\theta_1^L)\\
 &\qquad=
 u_1^{G^{\rm A}}(h_\emptyset,\bs_1^{\rm A}(\theta_1'),
       \bs_2^{\rm A}(\theta_2^r),\bs_{-1,2}^{\rm A}(\0_{-1,2}),\bar\theta_1^L)
 =r.
\end{align*}
At price zero, bidder $1$ bids for $L$ units under sincere bidding and for $L-1$ units under the deviation. Hence they depart at $\{h_\emptyset\}$, and
Lemma~\ref{lem:equalpayoffs} implies
$M^{\rm XP}(G^{\rm A},\bs^{\rm A})\geq(L-1)\bar\theta+1$.

For the upper bound, take any bidder $i$, type $\theta_i$, deviation
$s_i'$, and earliest point of departure
$I_i^t\in\alpha(\bs_i^{\rm A}(\theta_i),s_i')$ with compatible opponents'
types. We show that at most $(L-1)\bar\theta+1$ cells suffice for this
comparison. All allocations, values, prices, and payments are integer
valued. Sincere utility is nonnegative because the sincere profile
implements a Vickrey rule. We consider six cases for this earliest point of departure and bound the number of cells in each.

\begin{enumerate}
\item Suppose $t=0$ and $\bs_i^{\rm A}(\theta_i)(I_i^0)<L$. Then
$\theta_{iL}=0$, so sincere utility lies between $0$ and
$(L-1)\bar\theta$. Lemma~\ref{lem:truthrange} gives the required frame.

\item Suppose $t=0$ and $\bs_i^{\rm A}(\theta_i)(I_i^0)=L$. The
deviation must bid less than $L$. If the clock stops at price zero, case~1 of Section~\ref{sec:ausubel-no-feedback} gives $y_i^*=y_i^0\leq L-1$. If it stops at a later price $t'$, the final allocation rules of Sections~\ref{sec:ausubel-no-feedback} and~\ref{sec:ausubel} and \eqref{eq:ausubel-bid-bounds} give $y_i^*\leq y_i^{t'-1}\leq y_i^0\leq L-1$. Her deviation payoff is therefore
at most $(L-1)\bar\theta$. In Lemma~\ref{lem:devrange}, $r_0\geq0$;
there are at most $(L-1)\bar\theta$ distinct integer deviation payoffs
strictly above $r_0$. Adding the cell for payoffs at most $r_0$ proves
the desired bound.

\item Suppose $t\geq1$ and $C_i^{t-1}>0$. The information set fixes
the bidder's past clinches and payments. The units already clinched
cannot be lost. Under sincere bidding, any additional unit has
nonnegative surplus, and at most $L-C_i^{t-1}\leq L-1$ additional
units can be obtained. Consequently, for every compatible
$\theta_{-i}$,
\begin{align*}
 \sum_{\ell=1}^{C_i^{t-1}}\theta_{i\ell}
       -\sum_{p=0}^{t-1}p c_i^p
 &\leq u_i^{G^{\rm A}}(h_\emptyset,\bs_i^{\rm A}(\theta_i),
             \bs_{-i}^{\rm A}(\theta_{-i}),\theta_i)\\
 &\leq (L-1)\bar\theta+
       \sum_{\ell=1}^{C_i^{t-1}}\theta_{i\ell}
       -\sum_{p=0}^{t-1}p c_i^p.
\end{align*}
There are at most $(L-1)\bar\theta+1$ integer payoffs in this fixed
interval. Lemma~\ref{lem:truthrange} therefore gives a frame with at most $(L-1)\bar\theta+1$ cells.

\item Suppose $t\geq1$, $C_i^{t-1}=0$, and $y_i^{t-1}<L$. The
bidder obtains at most $L-1$ units under sincere bidding. Her utility
therefore belongs to $\{0,\ldots,(L-1)\bar\theta\}$, and
Lemma~\ref{lem:truthrange} applies.

\item Suppose $t\geq1$, $C_i^{t-1}=0$, $y_i^{t-1}=L$, and
$\bs_i^{\rm A}(\theta_i)(I_i^t)<L$. Since values are integer and
sincere demand was $L$ at time $t-1$, we have $\theta_{iL}=t$.
All units acquired from this point onward cost at least $t$.
If fewer than $L$ units are obtained, utility is at most
$(L-1)\bar\theta$. If all $L$ units are obtained, the last unit has
nonpositive surplus because its value is $t$ and its price is at least $t$. Total sincere utility is then at most $(L-1)\bar\theta$. Sincere
utility is again an integer between $0$ and $(L-1)\bar\theta$, so
Lemma~\ref{lem:truthrange} gives a frame with at most $(L-1)\bar\theta+1$ cells.

\item Finally, suppose $t\geq1$, $C_i^{t-1}=0$, $y_i^{t-1}=L$,
and $\bs_i^{\rm A}(\theta_i)(I_i^t)=L$. Then $t<\bar\theta$ and
$s_i'(I_i^t)<L$. If the deviation gives the bidder at most $L-1$
units, her utility is at most $(L-1)(\bar\theta-t)$, since no unit
has previously been clinched and each unit costs at least $t$.
If the clock stops at a later price $t'>t$, the final allocation rules of Sections~\ref{sec:ausubel-no-feedback} and~\ref{sec:ausubel} and \eqref{eq:ausubel-bid-bounds} give
\[
 y_i^*\leq y_i^{t'-1}\leq y_i^t=s_i'(I_i^t)\leq L-1.
\]
Hence bidder $i$ can obtain all $L$ units only if the clock stops at price $t$ in case~2 of Section~\ref{sec:ausubel-no-feedback}. As $C_i^{t-1}=0$, she then pays $t$ for each unit and earns the single payoff $\sum_{\ell=1}^L\theta_{i\ell}-Lt$. Since $r_0\geq0$, allocations of at most $L-1$ units yield at most $(L-1)(\bar\theta-t)$ distinct integer payoffs above $r_0$. Receiving all $L$ units adds at most one further payoff above $r_0$. Allowing one cell for all payoffs at or below $r_0$, Lemma~\ref{lem:devrange} gives a frame with at most
\[
 (L-1)(\bar\theta-t)+2\leq(L-1)\bar\theta+1
\]
cells. The last inequality uses $L\geq2$ and $t\geq1$.
\end{enumerate}
These cases cover every earliest point of departure and establish the upper
bound.
\end{proof}

\section{Proofs of Lemma~\ref{lem:unrestricted} and Proposition~\ref{prop:unrestricted}}\label{app:unrestricted}

\subsection{Proof of Lemma~\ref{lem:unrestricted}}
\label{app:unrestricted-lower}

Consider any $(G,\bs)$ that $\XP$-implements a Vickrey rule $f^*$.
By Proposition~\ref{prop:gradual}, we can replace it, without increasing
$M^{\rm XP}$, by a gradual revelation mechanism with sincere
type-strategies. We therefore work with such a mechanism and suppose,
by contradiction, that
\[
 M^{\rm XP}(G,\bs)
   <\left\lfloor\frac L2\right\rfloor\bar\theta+1.
\]
In a sincere gradual revelation mechanism, a type profile reaches a history
$h$ if and only if $\theta_i\in\Phi_i(h)$ for every agent $i$. This follows
by induction on the length of $h$, since each action selects the unique
cell containing the moving agent's type. We use this observation below.

Write $\bar\theta_i^L=(\bar\theta,\ldots,\bar\theta)$ and let $\0_i$
denote the zero type. Inequalities between types are componentwise.
Without loss of generality, the agent moving at the initial history is
agent~1. If there were no decision, the mechanism could not implement a
Vickrey rule on this domain.

\medskip
\noindent\textit{Claim 1.}
If $\bar\theta_1^L\in\Phi_1(h_\emptyset,a_0)$, then
\[
 \theta_1\geq
 \bigl(\underbrace{\bar\theta,\ldots,\bar\theta}_{\lfloor L/2\rfloor},
       0,\ldots,0\bigr)
 \quad\Longrightarrow\quad
 \theta_1\in\Phi_1(h_\emptyset,a_0).
\]
\medskip

Suppose otherwise and fix such a $\theta_1$ outside
$\Phi_1(h_\emptyset,a_0)$. Then $\{h_\emptyset\}$ is an earliest point
of departure of $\bs_1(\bar\theta_1^L)$ and
$\bs_1(\theta_1)$. For each
$r\in\{0,\ldots,\lfloor L/2\rfloor\bar\theta\}$, define
\begin{equation}\label{eq:unrestricted-types}
 \theta_2^r=
 \left(
 \underbrace{\bar\theta,\ldots,\bar\theta}
             _{L-\lfloor r/\bar\theta\rfloor-1},
 \bar\theta-\operatorname{mod}(r,\bar\theta),
 \underbrace{0,\ldots,0}_{\lfloor r/\bar\theta\rfloor}
 \right).
\end{equation}
These types are well defined and satisfy
\begin{align}
 \theta_{2,L-\lfloor L/2\rfloor}^r=\bar\theta,
 \qquad
 \sum_{\ell=1}^L\theta_{2\ell}^r
 &=\bigl(L-\lfloor r/\bar\theta\rfloor-1\bigr)\bar\theta
    +\bar\theta-\operatorname{mod}(r,\bar\theta)\notag\\
 &=L\bar\theta-r.
 \label{eq:unrestricted-type-properties}
\end{align}
At both reported profiles
$(\bar\theta_1^L,\theta_2^r,\0_{-1,2})$ and
$(\theta_1,\theta_2^r,\0_{-1,2})$, at least $L$ marginal valuations equal
$\bar\theta$. Thus efficiency assigns all objects to marginal valuations
equal to $\bar\theta$. In particular, all marginal values of agent~2
that are not included among the opportunity costs paid by agent~1 equal
$\bar\theta$. It follows from \eqref{eq:unrestricted-type-properties} that, for $\theta'_1\in\{\bar\theta_1^L,\theta_1\}$,
\begin{align*}
 &u_1^G\bigl(h_\emptyset,\bs_1(\theta'_1),
       \bs_2(\theta_2^r),\bs_{-1,2}(\0_{-1,2}),
       \bar\theta_1^L\bigr)\\
 &\qquad=
 \sum_{\ell=L-y_1^*(\theta'_1,\theta_2^r,\0_{-1,2})+1}^{L}
             (\bar\theta-\theta_{2\ell}^r)
 =\sum_{\ell=1}^{L}(\bar\theta-\theta_{2\ell}^r)
 =r.
\end{align*}
Hence the two strategies have equal utilities at
$\lfloor L/2\rfloor\bar\theta+1$ distinct utility levels at this
earliest point of departure. Lemma~\ref{lem:equalpayoffs} contradicts the assumed
bound on $M^{\rm XP}$, proving Claim~1.

\medskip
\noindent\textit{Claim 2.}
For any
\[
 h\prec z^G\bigl(h_\emptyset,\bs_1(\bar\theta_1^L),
       \bs_2(\bar\theta_2^L),\bs_{-1,2}(\0_{-1,2})\bigr),
 \qquad i\in\{1,2\},
\]
and any
$\theta_i\geq
(\underbrace{\bar\theta,\ldots,\bar\theta}_{\lfloor L/2\rfloor},
 0,\ldots,0)$,
if $\bar\theta_i^L\in\Phi_i(h,a)$, then
$\theta_i\in\Phi_i(h,a)$.
\medskip

We show this by induction on the length of $h$. Claim~1 gives the result
at the initial decision; for the other agent the revelation set is
unchanged. Suppose the assertion holds at all earlier histories on the
displayed path. Then all the types specified in the claim belong to
$\Phi_i(h)$. If $i\ne P(h)$, the assertion follows from
$\Phi_i(h,a)=\Phi_i(h)$. If $i=P(h)$, suppose by contradiction that
$\bar\theta_i^L\in\Phi_i(h,a)$ but
$\theta_i\notin\Phi_i(h,a)$, and let $I_i$ contain $h$.
The two types followed the same actions before $h$, so
\[
 I_i\in\alpha\bigl(\bs_i(\bar\theta_i^L),
                          \bs_i(\theta_i)\bigr).
\]
Let $j$ be the other agent in $\{1,2\}$. For each
$r\in\{0,\ldots,\lfloor L/2\rfloor\bar\theta\}$, construct
$\theta_j^r$ by~\eqref{eq:unrestricted-types}, with the subscript $2$
replaced by $j$. Since
$\lfloor L/2\rfloor\leq L-\lfloor L/2\rfloor$, these types satisfy
\[
 \theta_j^r\geq
 \bigl(\underbrace{\bar\theta,\ldots,\bar\theta}_{\lfloor L/2\rfloor},
       0,\ldots,0\bigr).
\]
The induction hypothesis implies that $\theta_j^r\in\Phi_j(h)$.
All other agents' zero types also remain in their revelation sets along
the displayed path. Sincere play at
$(\bar\theta_i^L,\theta_j^r,\0_{-i,j})$ and at
$(\theta_i,\theta_j^r,\0_{-i,j})$ therefore reaches $h$. In particular,
\[
 (\theta_j^r,\0_{-i,j})\in
 \tilde{\Theta}_{-i}(I_i,\bs_{-i}).
\]
The calculation in Claim~1 gives
\begin{align*}
 &u_i^G\bigl(h_\emptyset,\bs_i(\bar\theta_i^L),
       \bs_j(\theta_j^r),\bs_{-i,j}(\0_{-i,j}),
       \bar\theta_i^L\bigr)\\
 &\qquad=
 u_i^G\bigl(h_\emptyset,\bs_i(\theta_i),
       \bs_j(\theta_j^r),\bs_{-i,j}(\0_{-i,j}),
       \bar\theta_i^L\bigr)=r.
\end{align*}
Lemma~\ref{lem:equalpayoffs} again gives a contradiction. This completes
the induction.

\medskip
\noindent\textit{Claim 3.}
Consider any $\theta=(\theta_1,\theta_2,\0_{-1,2})$ such that
\[
 \theta_i\geq
 \bigl(\underbrace{\bar\theta,\ldots,\bar\theta}_{\lfloor L/2\rfloor},
       0,\ldots,0\bigr),\qquad i=1,2.
\]
Along the sincere path at $\theta$, we have
$\bar\theta_i^L\in\Phi_i(h)$ for $i=1,2$ and
$\0_i\in\Phi_i(h)$ for $i\notin\{1,2\}$, including at the terminal
history.
\medskip

Again use induction. The assertion holds at $h_\emptyset$. Suppose it
holds at a nonterminal history $h$ on the sincere path and the next
action is $a$. For an agent outside $\{1,2\}$, sincerity preserves her
zero type; for a nonmoving agent the revelation set is unchanged.
Consider the remaining case $P(h)=i\in\{1,2\}$. If
$\bar\theta_i^L\notin\Phi_i(h,a)$, there is another action $a'$
with $\bar\theta_i^L\in\Phi_i(h,a')$. By the induction hypothesis,
the profile $(\bar\theta_1^L,\bar\theta_2^L,\0_{-1,2})$ also reaches
$h$. Claim~2 therefore implies that $\theta_i\in\Phi_i(h,a')$.
But sincerity of the actual play implies
$\theta_i\in\Phi_i(h,a)$, contradicting the fact that the successor
revelation sets form a partition. Thus the assertion also holds after
$a$.

Finally, let
\[
 \theta_2=
 \bigl(\underbrace{\bar\theta,\ldots,\bar\theta}_{L-\lfloor L/2\rfloor},
       0,\ldots,0\bigr),\qquad
 \theta'_2=
 \bigl(\underbrace{\bar\theta,\ldots,\bar\theta}_{L-\lfloor L/2\rfloor},
       1,0,\ldots,0\bigr).
\]
Both types satisfy the lower bound in Claim~3. We show that their
sincere paths, with agent~1 of type $\bar\theta_1^L$ and all other
agents of type zero, coincide. At any common nonterminal history, an
agent other than agent~2 chooses the same action on both paths. If
agent~2 moves, Claim~3 implies that her action under $\theta_2$
preserves $\bar\theta_2^L$ in the revelation set. The profile
$(\bar\theta_1^L,\bar\theta_2^L,\0_{-1,2})$ reaches this history, so
Claim~2 implies that the same action preserves $\theta'_2$. Sincerity
therefore selects the same action under $\theta'_2$. By finite depth,
\begin{align}
 &z^G\bigl(h_\emptyset,\bs_1(\bar\theta_1^L),
       \bs_2(\theta_2),\bs_{-1,2}(\0_{-1,2})\bigr)
 \notag\\[-2pt]
 &\qquad=
 z^G\bigl(h_\emptyset,\bs_1(\bar\theta_1^L),
       \bs_2(\theta'_2),\bs_{-1,2}(\0_{-1,2})\bigr).
 \label{eq:unrestricted-terminal}
\end{align}
However, the Vickrey outcomes at these two profiles differ. Indeed,
agent~1's utility is respectively
$\lfloor L/2\rfloor\bar\theta$ and
$\lfloor L/2\rfloor\bar\theta-1$, independently of how ties at
$\bar\theta$ are resolved. Since the mechanism implements $f^*$,
this contradicts~\eqref{eq:unrestricted-terminal}. The lower bound
follows. \hfill$\square$

\subsection{Proof of Proposition~\ref{prop:unrestricted}}
\label{app:unrestricted-upper}

Lemma~\ref{lem:unrestricted} gives the lower bound. It therefore suffices to show that
\[
 M^{\rm XP}(G^*,\bs^*)
 \leq\left\lfloor\frac L2\right\rfloor\bar\theta+1.
\]
Take any agent $i$, type $\theta_i$, deviating strategy $s'_i$, and
$I_i^t\in\alpha(\bs^*_i(\theta_i),s'_i)$ with a nonempty
set of compatible opponents' types. At this information set the
auctioneer announces $B_i^t$ and
$\theta_{-B_i^t}^{\mathrm{high}}$. As in
Lemma~\ref{lem:devrange}, let
\begin{align*}
 r_0&=\min_{\theta_{-i}\in
              \tilde{\Theta}_{-i}(I_i^t,\bs^*_{-i})}
 u_i^{G^*}(h_\emptyset,\bs^*_i(\theta_i),
                  \bs^*_{-i}(\theta_{-i}),\theta_i),\\
 U_i&=\bigl\{
 u_i^{G^*}(h_\emptyset,s'_i,
                 \bs^*_{-i}(\theta_{-i}),\theta_i):
 \theta_{-i}\in
 \tilde{\Theta}_{-i}(I_i^t,\bs^*_{-i})\bigr\}.
\end{align*}
We consider two cases.

\medskip
\noindent\textit{Case 1: $B_i^t=\{i\}$.}
Agent $i$ is the only active bidder. The announced vector is therefore
\[
 \theta_{-B_i^t}^{\mathrm{high}}
   =(\theta_{-i}[L],\theta_{-i}[L-1],\ldots,\theta_{-i}[1])
\]
at every compatible opponent type profile. This is her full Vickrey
price schedule, so her sincere utility is constant across the
information set. Ex-post optimality gives
\[
 r_0\geq
 u_i^{G^*}(h_\emptyset,s'_i,
                   \bs^*_{-i}(\theta_{-i}),\theta_i)
 \quad\text{for every compatible }\theta_{-i}.
\]
Thus one cell suffices.

\medskip
\noindent\textit{Case 2: $B_i^t\ne\{i\}$.}
At least one opponent is still active. Since the sincere outcome is
a Vickrey outcome, $r_0\geq0$. We show that every deviating utility
is at most $\lfloor L/2\rfloor\bar\theta$. Fix a compatible
$\theta_{-i}$. Any opponent who is still active has median valuation
at least $t$. Moreover, if agent $i$ reveals a type at this decision,
the last revealer is another agent whose median valuation is at
least $t$.

Suppose first that
$\bs^*_i(\theta_i)(I_i^t)=Y^t$, whereas the departure is
a report $\theta'_i$ with $\theta'_{i\ell^*}=t$. Agent $i$ then
receives at most $\lfloor L/2\rfloor$ objects. To see this, if she
received more, her last assigned marginal value would be at most
$t$, whereas the last revealer has at least $\ell^*$ marginal values
weakly above $t$. Efficiency, together with priority for the last
revealer at ties, would then require more than $L$ objects to be
allocated. This is impossible. Payments are nonnegative, so
\[
 u_i^{G^*}(h_\emptyset,s'_i,
               \bs^*_{-i}(\theta_{-i}),\theta_i)
 \leq\left\lfloor\frac L2\right\rfloor\bar\theta.
\]

Suppose instead that the sincere action is the report $\theta_i$,
so that $\theta_{i\ell^*}=t$. The same quantity argument applies
to the sincere outcome. Ex-post optimality then gives
\begin{align*}
 u_i^{G^*}(h_\emptyset,s'_i,
               \bs^*_{-i}(\theta_{-i}),\theta_i)
 &\leq
 u_i^{G^*}(h_\emptyset,\bs^*_i(\theta_i),
               \bs^*_{-i}(\theta_{-i}),\theta_i)\\
 &\leq\left\lfloor\frac L2\right\rfloor\bar\theta.
\end{align*}
This also covers a departure to another report at $t=T$.

All utilities are integers. If $r_0$ exceeds the displayed bound,
one cell suffices. Otherwise the utility values above $r_0$, together
with the cell containing all values at most $r_0$, require at most
$\lfloor L/2\rfloor\bar\theta+1$ cells by
Lemma~\ref{lem:devrange}. This proves the required upper bound. Together with Lemma~\ref{lem:unrestricted}, it establishes the equality in Proposition~\ref{prop:unrestricted}. \hfill$\square$

\section{Proof of Proposition~\ref{prop:nboptimal}}\label{app:payoff-nonbossiness}

Appendix~\ref{app:nboptimal} establishes the lower bound and computes the degree of the Ausubel auction with aggregate-demand feedback. Appendix~\ref{app:nonbossy} shows that sincere bidding in this auction is non-bossy in payoffs.

\subsection{First half of the statement (lower bound)}
\label{app:nboptimal}

Suppose that a Vickrey rule $f^*$ is $\XP$-implemented by $(G,\bs)$ and
$\bs\in\XP(G)$ is non-bossy in payoffs. Let
\[
 \theta_1=(\bar\theta,\ldots,\bar\theta,1),\qquad
 \theta_1'=(\bar\theta,\ldots,\bar\theta,0),\qquad
 \theta_2=(1,0,\ldots,0).
\]
We first record two implications of the Vickrey rule that will replace any
appeal to the seller's payoff.

For every $\theta_{-1}\ne0_{-1}$,
\begin{equation}\label{eq:nb-own-equality}
\begin{split}
 &u_1^G(h_\emptyset,\bs_1(\theta_1),
                 \bs_{-1}(\theta_{-1}),\theta_1)\\
 &\qquad=
 u_1^G(h_\emptyset,\bs_1(\theta_1'),
                 \bs_{-1}(\theta_{-1}),\theta_1).
\end{split}
\end{equation}
To see this, some opponent's first marginal value is at least $1$. The maximum
total reported value attainable with $\theta_1$ is therefore unchanged if her
last marginal value is reduced from $1$ to $0$: the last unit can instead be
assigned to an opponent whose marginal value is at least $1$. Moreover, with
the report $\theta_1'$, agent $1$ cannot receive all $L$ units, so her true
value for her allocation agrees with its value under that report. The Vickrey
utility formula, which subtracts the maximum total value attainable without
agent $1$ from the maximum total reported value, yields
\eqref{eq:nb-own-equality}. This argument holds regardless of how the Vickrey rule breaks ties.

For every $\theta_2'\ne0_2$, we also have
\begin{equation}\label{eq:nb-opponent-gain}
\begin{split}
 &u_2^G(h_\emptyset,\bs_1(\theta_1'),
       \bs_2(\theta_2'),\bs_{-1,2}(\0_{-1,2}),\theta_2')\\
 &\qquad=
 u_2^G(h_\emptyset,\bs_1(\theta_1),
       \bs_2(\theta_2'),\bs_{-1,2}(\0_{-1,2}),\theta_2')+1.
\end{split}
\end{equation}
Indeed, the maximum total reported value is again unchanged. Without agent
$2$, however, that value is $(L-1)\bar\theta+1$ under $\theta_1$ and
$(L-1)\bar\theta$ under $\theta_1'$, since every other bidder has zero type.
The Vickrey utility formula for agent $2$ gives
\eqref{eq:nb-opponent-gain}.

\paragraph{Step 1.}
There exists
$I_1\in\alpha(\bs_1(\theta_1),\bs_1(\theta_1'))$ such that
$(\theta_2,\0_{-1,2})\in\tilde{\Theta}_{-1}(I_1,\bs_{-1})$.
Otherwise the two strategies would induce the same play against
$(\bs_2(\theta_2),\bs_{-1,2}(\0_{-1,2}))$ and hence the same
terminal outcome. This contradicts \eqref{eq:nb-opponent-gain}, which shows
that agent $2$'s utility differs between the two outcomes.

\paragraph{Step 2.}
We show that $\0_{-1}\in\tilde{\Theta}_{-1}(I_1,\bs_{-1})$. Suppose
otherwise. Every compatible opponents' type profile would then be nonzero,
so \eqref{eq:nb-own-equality} would imply that agent $1$'s utility is unchanged
at every such profile when she replaces $\bs_1(\theta_1)$ with
$\bs_1(\theta_1')$. Payoff non-bossiness would require all other
bidders' utilities to be unchanged at every compatible profile. But Step 1
places $(\theta_2,\0_{-1,2})$ in that set, and
\eqref{eq:nb-opponent-gain} shows that agent $2$'s utility increases by $1$
there. This contradiction proves the claim.

\paragraph{Step 3.}
For every $\theta_2'\in\Theta_2$, we show that
$(\theta_2',\0_{-1,2})\in\tilde{\Theta}_{-1}(I_1,\bs_{-1})$.
The claim is already established for $\theta_2'=\0_2$ and $\theta_2'=\theta_2$.
For any other nonzero $\theta_2'$, equation \eqref{eq:nb-opponent-gain} and the
argument of Step 1 yield
\[
 I_1'\in\alpha(\bs_1(\theta_1),\bs_1(\theta_1')),
 \qquad
 (\theta_2',\0_{-1,2})\in
 \tilde{\Theta}_{-1}(I_1',\bs_{-1}).
\]
Equations \eqref{eq:nb-own-equality}--\eqref{eq:nb-opponent-gain} and Step 2's
argument then give
$\0_{-1}\in\tilde{\Theta}_{-1}(I_1',\bs_{-1})$.

We claim that $I_1'=I_1$. By perfect recall, if an information set is
compatible with a fixed opponents' strategy profile and with each of two own
strategies up to their earliest point of departure, both strategies reach that
information set against the fixed opponents' profile. In particular, both
$I_1$ and $I_1'$ are reached under each of
\[
 (\bs_1(\theta_1),\bs_{-1}(\0_{-1}))
 \quad\text{and}\quad
 (\bs_1(\theta_1'),\bs_{-1}(\0_{-1})).
\]
On either realized path the two information sets are ordered. If one strictly
preceded the other, the two strategies would take different actions at the
earlier information set, yet both would subsequently reach the later one.
This would violate perfect recall. Thus the information sets coincide,
proving the claim and completing Step 3.

\paragraph{Step 4.}
For each integer $k\in\{0,1,\ldots,(L-1)\bar\theta\}$, choose
$\theta_2'\in\Theta_2$ such that
\[
 \theta_{21}'=\bar\theta,
 \qquad
 \sum_{\ell=2}^L\theta_{2\ell}'=(L-1)\bar\theta-k.
\]
Such a nonincreasing integer vector exists for every indicated $k$: any
integer between $0$ and $(L-1)\bar\theta$ can be distributed among $L-1$
entries bounded by $\bar\theta$ and then sorted. Against
$(\theta_2',\0_{-1,2})$, the maximum total reported value under either report
of agent $1$ is $L\bar\theta$. The maximum without her is
$\sum_{\ell=1}^L\theta_{2\ell}'$. Thus
\begin{align*}
 &u_1^G(h_\emptyset,\bs_1(\theta_1),
       \bs_2(\theta_2'),\bs_{-1,2}(\0_{-1,2}),\theta_1)\\
 &\qquad=
 u_1^G(h_\emptyset,\bs_1(\theta_1'),
       \bs_2(\theta_2'),\bs_{-1,2}(\0_{-1,2}),\theta_1)=k.
\end{align*}
Step 3 puts all these opponents' profiles in the same set
$\tilde{\Theta}_{-1}(I_1,\bs_{-1})$. Since
$I_1\in\alpha(\bs_1(\theta_1),\bs_1(\theta_1'))$, distinct common
utility levels must belong to different cells of a frame satisfying the
obviousness inequalities. Lemma~\ref{lem:equalpayoffs} therefore gives
$M^{\rm XP}(G,\bs)\ge(L-1)\bar\theta+1$.
Finally, Lemma~\ref{prop:ausubel} gives
$M^{\rm XP}(G^{\rm A},\bs^{\rm A})=(L-1)\bar\theta+1$, establishing the
first claim of Proposition~\ref{prop:nboptimal}.\hfill$\square$

\subsection{Second half of the statement (payoff non-bossiness)}
\label{app:nonbossy}

Consider the Ausubel auction with feedback $G^{\rm A}$ of Section~\ref{sec:ausubel}, in which $d_k^\tau=y_k^\tau$ for every bidder $k$ and every round $\tau$. We first record a property of the tie-breaking rule of Section~\ref{sec:ausubel-no-feedback}. Suppose that the clock stops at a price $\tau\ge1$ with $\sum_k y_k^\tau<L$, and let $y_k^{\tau-1}$ and $y_k^\tau$ be the bids of bidder $k$ in the last two rounds. The tie-breaking rule then assigns the remaining $L-\sum_k y_k^\tau\ge1$ units. Suppose in addition that exactly two bidders bid positive quantities at $\tau-1$ and that they are adjacent in the cyclic order, that is, $\{k\in\calN:y_k^{\tau-1}>0\}=\{j,j^+\}$ for some bidder $j$. Then
\begin{equation}\label{eq:nb-adjacent}
 y_j^*=y_j^\tau+\min\Bigl\{L-\sum_{k}y_k^\tau,\;y_j^{\tau-1}-y_j^\tau\Bigr\}.
\end{equation}
Indeed, since $n\ge3$, some bidder $k$ has $y_k^{\tau-1}=0<L$. The tie-breaking rule therefore visits the bidders in the cyclic order that starts at $m^+$, and $y_m^{\tau-1}=0$, so that $m\notin\{j,j^+\}$. This order visits $j$ before $j^+$, and every bidder $k$ visited before $j$ has $y_k^{\tau-1}=y_k^\tau=0$ and receives no additional unit. Hence all $L-\sum_k y_k^\tau$ remaining units are still unassigned when $j$ is reached, which gives \eqref{eq:nb-adjacent}.

Fix $i\in\calN$, $\theta_i\in\Theta_i$, a deviation $s_i'\in S_i^{G^{\rm A}}$, and an earliest point of departure $I_i^t\in\alpha(\bs_i^{\rm A}(\theta_i),s_i')$ with $\tilde{\Theta}_{-i}(I_i^t,\bs_{-i}^{\rm A})\ne\varnothing$. Write $y_i^t=\bs_i^{\rm A}(\theta_i)(I_i^t)$ for the sincere bid at $I_i^t$. Write $(y_i^\tau)_{\tau<t}$ and $(y_{-i}^\tau)_{\tau<t}$, where $y_{-i}^\tau=\sum_{j\ne i}y_j^\tau$, for bidder $i$'s own past bids and the opponents' past aggregate bids that define $I_i^t$ in \eqref{eq:aggregate-information}. By \eqref{eq:ausubel-clinch}, they determine $C_i^\tau=\max\{0,L-y_{-i}^\tau\}$ for every $\tau<t$. The two strategies agree along the path to this information set at every earlier price. If $t<\bar\theta$, we construct a compatible opponents' type profile at which $s_i'$ gives $i$ a strictly lower payoff than $\bs_i^{\rm A}(\theta_i)$, as required by Definition~\ref{def:nonbossy}(i). If $t=\bar\theta$, we show that every opponent's payoff is unchanged at every compatible profile, as required by condition (ii).

\paragraph{Case 1. The initial price ($t=0$).}
Here $y_i^0=Q(0;\theta_i)$, so $\theta_{i\ell}\ge1$ for $\ell\le y_i^0$ and $\theta_{i\ell}=0$ for $\ell>y_i^0$. Every $\theta_{-i}\in\Theta_{-i}$ is compatible with $I_i^0$.

Suppose first that $s_i'(I_i^0)<y_i^0$. Let $\theta_{-i}=\0_{-i}$. Every opponent bids $Q(0;\0_j)=0$, so the sum of the bids at price zero is at most $L$ under either bid of $i$. The clock stops at price zero, and case~1 of Section~\ref{sec:ausubel-no-feedback} gives $i$ exactly her bid at price zero. Her loss from $s_i'$ is $\sum_{\ell=s_i'(I_i^0)+1}^{y_i^0}\theta_{i\ell}>0$.

Suppose next that $s_i'(I_i^0)>y_i^0$. Let $\theta_{i^+\ell}=1$ for $\ell\le L-y_i^0$, let $\theta_{i^+\ell}=0$ for $\ell>L-y_i^0$, and let $\theta_j=\0_j$ for every $j\ne i,i^+$. At price zero, $i^+$ bids $L-y_i^0$ and every other opponent bids $0$. Under $\bs_i^{\rm A}(\theta_i)$, the sum of the bids is $L$, so the clock stops and $i$ receives $y_i^0$ units at price zero. Under $s_i'$, the sum of the bids is $s_i'(I_i^0)+L-y_i^0>L$, so the clock continues, and \eqref{eq:ausubel-clinch} gives
\[
 C_i^0=y_i^0,\qquad C_{i^+}^0=L-s_i'(I_i^0),\qquad
 C_j^0=0\quad(j\ne i,i^+).
\]
Let $I_i^1$ be the information set reached under $s_i'$. At price one, \eqref{eq:sincere-ausubel} gives the bids $L-s_i'(I_i^0)$ for $i^+$ and $0$ for every $j\ne i,i^+$, and \eqref{eq:ausubel-bid-bounds} gives $y_i^0\le s_i'(I_i^1)\le s_i'(I_i^0)$. The sum of the bids is $s_i'(I_i^1)+L-s_i'(I_i^0)\le L$, so the clock stops at price one. If $s_i'(I_i^1)=s_i'(I_i^0)$, case~1 of Section~\ref{sec:ausubel-no-feedback} gives $y_i^*=s_i'(I_i^0)$. If $s_i'(I_i^1)<s_i'(I_i^0)$, then $s_i'(I_i^0)-s_i'(I_i^1)$ units remain. At price zero, exactly $i$ and $i^+$ bid positive quantities, because $s_i'(I_i^0)>y_i^0\ge0$ and $L-y_i^0>L-s_i'(I_i^0)\ge0$. Hence \eqref{eq:nb-adjacent} with $\tau=1$ and $j=i$ gives $y_i^*=s_i'(I_i^1)+\bigl(s_i'(I_i^0)-s_i'(I_i^1)\bigr)=s_i'(I_i^0)$. Either way, $i$ buys exactly $s_i'(I_i^0)-y_i^0$ additional units at price one. Each has value zero, so her loss equals $s_i'(I_i^0)-y_i^0>0$.

\paragraph{Case 2. An intermediate price ($1\le t<\bar\theta$).}
We first construct opponents' types that are compatible with $I_i^t$. Fix an ordering $j_1,\ldots,j_{n-1}$ of the opponents. For every $\tau<t$, split the aggregate bid $y_{-i}^\tau$ among them by
\begin{equation}\label{eq:nb-block-paths}
 y_{j_r}^{\tau}=\min\{L,\max\{0,y_{-i}^{\tau}-(r-1)L\}\},
 \qquad 0\le\tau<t,\quad 1\le r\le n-1 .
\end{equation}
Then $\sum_{r=1}^{n-1}y_{j_r}^{\tau}=y_{-i}^{\tau}$ for every $\tau<t$, and $L\ge y_j^0\ge\cdots\ge y_j^{t-1}$ for every opponent $j$. For each opponent $j$, let $\theta_j$ be the type whose sincere demands are
\[
 Q(\tau;\theta_j)=y_j^\tau\quad(\tau<t),\qquad
 Q(t;\theta_j)\in\{0,\ldots,y_j^{t-1}\},\qquad
 Q(\tau;\theta_j)=0\quad(\tau>t),
\]
where the value of $Q(t;\theta_j)$ is specified in each case below. That is, $\theta_{j\ell}=\min\{p\in\{0,\ldots,\bar\theta\}:Q(p;\theta_j)<\ell\}$, as in Step~1 of Appendix~\ref{app:proof-no-feedback}. The first $Q(t;\theta_j)$ units have value $t+1\le\bar\theta$, the next $y_j^{t-1}-Q(t;\theta_j)$ units have value $t$, and all other units have values below $t$.

Pair these opponents' bids with $i$'s bids recorded at $I_i^t$. At every earlier price $\tau<t$, $\sum_k y_k^\tau=y_i^\tau+y_{-i}^\tau>L$, since the clock continued. For $1\le\tau<t$, monotonicity of each bid path gives
\[
 C_j^{\tau-1}
 =\max\Bigl\{0,L-\sum_{k\ne j}y_{k}^{\tau-1}\Bigr\}
 \le \max\Bigl\{0,L-\sum_{k\ne j}y_{k}^\tau\Bigr\}\le y_j^\tau .
\]
Hence $C_j^{\tau-1}\le y_j^\tau\le y_j^{\tau-1}$, and \eqref{eq:sincere-ausubel} with $Q(\tau;\theta_j)=y_j^\tau$ gives $\bs_j^{\rm A}(\theta_j)(I_j^\tau)=y_j^\tau$ for $1\le\tau<t$. At $\tau=0$ the sincere bid is $Q(0;\theta_j)=y_j^0$. By induction $i$ observes the same past aggregate bids and makes the same bids under either strategy up to $t$. Her past clinches and payments also agree by \eqref{eq:ausubel-clinch} and \eqref{eq:ausubel-payment}. Hence each profile constructed below belongs to $\tilde{\Theta}_{-i}(I_i^t,\bs_{-i}^{\rm A})$. Since $\sum_k y_k^{t-1}>L$, \eqref{eq:ausubel-clinch} also gives $C_j^{t-1}\le y_j^{t-1}$. By \eqref{eq:sincere-ausubel}, the opponents' sincere bids at $t$, which are the same under both strategies of $i$, are therefore
\begin{equation}\label{eq:nb-bid-t}
 y_j^t=\max\{Q(t;\theta_j),C_j^{t-1}\},\qquad j\ne i .
\end{equation}

At $I_i^t$ both bids lie in $[C_i^{t-1},y_i^{t-1}]$. If the deviation raises demand, then $y_i^t<s_i'(I_i^t)\le y_i^{t-1}$, so \eqref{eq:sincere-ausubel} gives $Q(t;\theta_i)\le y_i^t$, that is, $\theta_{i\ell}\le t$ for every $\ell>y_i^t$. If the deviation lowers demand, then $y_i^t>s_i'(I_i^t)\ge C_i^{t-1}$, so $Q(t;\theta_i)\ge y_i^t$, that is, $\theta_{i\ell}\ge t+1$ for every $\ell\le y_i^t$.

\noindent\emph{Case 2(a). The deviation raises demand: $s_i'(I_i^t)>y_i^t$.}
Let $j_1=i^+$ in \eqref{eq:nb-block-paths}, so that $y_{i^+}^{t-1}=\min\{L,y_{-i}^{t-1}\}$, and let
\[
 Q(t;\theta_{i^+})=L-y_i^t,\qquad Q(t;\theta_j)=0\quad(j\ne i,i^+).
\]
This choice is admissible, that is, $L-y_i^t\le y_{i^+}^{t-1}$, since $y_i^t\ge C_i^{t-1}=\max\{0,L-y_{-i}^{t-1}\}$. Moreover,
\[
 C_{i^+}^{t-1}\le L-y_i^{t-1}\le L-y_i^t,\qquad
 C_j^{t-1}=0\quad(j\ne i,i^+).
\]
The first inequality follows from \eqref{eq:ausubel-clinch}. For $j\ne i,i^+$, if $y_{-i}^{t-1}\le L$, then $y_j^{t-1}=0$ and $C_j^{t-1}\le y_j^{t-1}$; if $y_{-i}^{t-1}>L$, then $y_{i^+}^{t-1}=L$ and \eqref{eq:ausubel-clinch} gives $C_j^{t-1}=0$. By \eqref{eq:nb-bid-t}, $y_{i^+}^t=L-y_i^t$ and $y_j^t=0$ for $j\ne i,i^+$.

Under $\bs_i^{\rm A}(\theta_i)$, the sum of the bids at $t$ is $L$, so the clock stops at $t$ and $y_i^*=y_i^t$. Under $s_i'$, the sum of the bids at $t$ is $s_i'(I_i^t)+L-y_i^t>L$, and $t<\bar\theta$, so the clock advances with
\[
 C_i^t=y_i^t,\qquad C_{i^+}^t=L-s_i'(I_i^t),\qquad C_j^t=0\quad(j\ne i,i^+).
\]
Let $I_i^{t+1}$ be the information set reached under $s_i'$. Because $Q(t+1;\theta_j)=0$ for every opponent $j$, \eqref{eq:sincere-ausubel} gives the bids $L-s_i'(I_i^t)$ for $i^+$ and $0$ for every $j\ne i,i^+$ at $t+1$, and \eqref{eq:ausubel-bid-bounds} gives $y_i^t\le s_i'(I_i^{t+1})\le s_i'(I_i^t)$. The sum of the bids is $s_i'(I_i^{t+1})+L-s_i'(I_i^t)\le L$, so the clock stops at $t+1$. If $s_i'(I_i^{t+1})=s_i'(I_i^t)$, case~1 of Section~\ref{sec:ausubel-no-feedback} gives $y_i^*=s_i'(I_i^t)$. If $s_i'(I_i^{t+1})<s_i'(I_i^t)$, then $s_i'(I_i^t)-s_i'(I_i^{t+1})$ units remain. At $t$, exactly $i$ and $i^+$ bid positive quantities, because $s_i'(I_i^t)>y_i^t\ge0$ and $y_{i^+}^t=L-y_i^t>L-s_i'(I_i^t)\ge0$. Hence \eqref{eq:nb-adjacent} with $\tau=t+1$ and $j=i$ gives $y_i^*=s_i'(I_i^t)$ again. Thus, under every continuation of the deviation, $i$ acquires the first $y_i^t$ units at the same prices as under sincere bidding and buys the units $\ell$ with $y_i^t<\ell\le s_i'(I_i^t)$ at $t+1$. Since $\theta_{i\ell}\le t$ for these units, the deviation's payoff difference is
\begin{align*}
 &u_i^{G^{\rm A}}(h_\emptyset,s_i',\bs_{-i}^{\rm A}(\theta_{-i}),\theta_i)
 -u_i^{G^{\rm A}}(h_\emptyset,\bs_i^{\rm A}(\theta_i),\bs_{-i}^{\rm A}(\theta_{-i}),\theta_i)\\
 &\hspace{12mm}=\sum_{\ell=\bs_i^{\rm A}(\theta_i)(I_i^t)+1}^{s_i'(I_i^t)}
       \bigl(\theta_{i\ell}-(t+1)\bigr)<0 .
\end{align*}

\noindent\emph{Case 2(b). The deviation lowers demand: $s_i'(I_i^t)<y_i^t$.}
Let $j_1=i^-$ in \eqref{eq:nb-block-paths}, so that $y_{i^-}^{t-1}=\min\{L,y_{-i}^{t-1}\}$, and let
\[
 Q(t;\theta_{i^-})=L-y_i^t,\qquad Q(t;\theta_j)=0\quad(j\ne i,i^-).
\]
By the argument of Case~2(a), with $i^-$ in place of $i^+$, this choice is admissible, and
\[
 C_{i^-}^{t-1}\le L-y_i^{t-1}\le L-y_i^t,\qquad
 C_j^{t-1}=0\quad(j\ne i,i^-).
\]
By \eqref{eq:nb-bid-t}, $y_{i^-}^t=L-y_i^t$ and $y_j^t=0$ for $j\ne i,i^-$. Under $\bs_i^{\rm A}(\theta_i)$, the sum of the bids at $t$ is $L$, so the clock stops at $t$ and $y_i^*=y_i^t$. Under $s_i'$, the sum of the bids at $t$ is $s_i'(I_i^t)+L-y_i^t<L$, so the clock stops at $t$ and $y_i^t-s_i'(I_i^t)\ge1$ units remain. We show that $y_i^*\le y_i^t-1$ under $s_i'$.

First suppose that $y_k^{t-1}<L$ for some bidder $k$, so that the tie-breaking rule visits the bidders in the cyclic order that starts at $m^+$. Then $m\ne i^-$. Indeed, if $y_{-i}^{t-1}\le L$, then $y_{i^-}^{t-1}=y_{-i}^{t-1}\ge1$, because $y_i^{t-1}+y_{-i}^{t-1}>L\ge y_i^{t-1}$, whereas $y_j^{t-1}=0$ for every $j\ne i,i^-$, and such a bidder $j$ exists because $n\ge3$. If $y_{-i}^{t-1}>L$, then $y_{i^-}^{t-1}=L>y_k^{t-1}$. This order therefore visits $i^-$ before $i$, because $i=(i^-)^+$ and $m\ne i^-$. Since $s_i'(I_i^t)\ge C_i^{t-1}=\max\{0,L-y_{-i}^{t-1}\}$,
\[
 y_{i^-}^{t-1}-y_{i^-}^t=\min\{L,y_{-i}^{t-1}\}-(L-y_i^t)\ge y_i^t-s_i'(I_i^t).
\]
Hence $i^-$ receives every unit that is still unassigned when she is reached, and no unit is left when $i$ is reached. Thus $y_i^*=s_i'(I_i^t)$.

Now suppose that $y_k^{t-1}=L$ for every bidder $k$. If $i=1$, then $i^-=n\ge3$. When $y_1^t<L$, we have $y_n^t=L-y_1^t>0$, so bidder~2 receives all remaining units and $y_1^*=s_1'(I_1^t)$. When $y_1^t=L$, every opponent bids $0$ at $t$, so bidder~1 receives all remaining units but one and $y_1^*=L-1$. If $i=2$, then $i^-=1$, and $y_j^t=0$ for every $j\ge3$. When $s_2'(I_2^t)>0$, bidder~1 receives all remaining units and $y_2^*=s_2'(I_2^t)$. When $s_2'(I_2^t)=0$, bidder~1 receives all remaining units but one. Because $y_1^t=L-y_2^t$, the last unit goes to bidder~2 if $y_2^t\ge2$ and to bidder~3 if $y_2^t=1$, so $y_2^*=1$ in the first case and $y_2^*=0$ in the second. If $i\ge3$, then $1\notin\{i,i^-\}$, so $y_1^t=0\le L-2$. The tie-breaking rule then gives every remaining unit to bidder~1 or bidder~2, and $y_i^*=s_i'(I_i^t)$. In each case $y_i^*\le y_i^t-1$.

Under both strategies the clock stops at $t$, so $i$ keeps the $C_i^{t-1}$ units clinched before $t$ at the same prices and pays $t$ for every other unit that she receives. Since $\theta_{i\ell}\ge t+1$ for every $\ell\le y_i^t$, her loss from $s_i'$ is
\[
 \sum_{\ell=y_i^*+1}^{y_i^t}(\theta_{i\ell}-t)>0,
\]
where $y_i^*$ is the quantity that $i$ receives under $s_i'$.
This completes condition (i) for all intermediate prices.

\paragraph{Case 3. The highest price ($t=\bar\theta$).}
Fix any $\theta_{-i}\in\tilde{\Theta}_{-i}(I_i^t,\bs_{-i}^{\rm A})$. Every opponent bids $C_j^{t-1}$, since $Q(t;\theta_j)=0$. We show that
\[
 \sum_{j\ne i}C_j^{t-1}\le L-y_i^{t-1}.
\]
If all these clinches are zero, the bound follows from $y_i^{t-1}\le L$. Otherwise choose an opponent $j$ with $C_j^{t-1}>0$. Her clinch is $y_j^{t-1}-(y_i^{t-1}+y_{-i}^{t-1}-L)$, while every other opponent $k$ has $C_k^{t-1}\le y_k^{t-1}$. Summing gives the displayed bound. Since every admissible bid by $i$ is at most $y_i^{t-1}$, the sum of the bids at $t$ is at most $L$ under either strategy. The clock therefore stops at $t$ under case~1 or case~2 of Section~\ref{sec:ausubel-no-feedback}, and the additional case of Section~\ref{sec:ausubel}, in which the bids at the highest price exceed $L$, does not arise.

For every $j\ne i$, these two cases give $C_j^{t-1}\le y_j^*\le y_j^{t-1}$ under both strategies. If $\ell$ lies between $C_j^{t-1}+1$ and $y_j^{t-1}$, then $y_j^{t-1}\ge\ell>C_j^{t-1}\ge C_j^{t-2}$. By \eqref{eq:sincere-ausubel} at $t-1$, $Q(t-1;\theta_j)\ge y_j^{t-1}\ge\ell$, so $\theta_{j\ell}>t-1$ and consequently $\theta_{j\ell}=t=\bar\theta$. Every unit received in the final round therefore has value equal to its price. Earlier clinches and payments coincide under the two strategies. For this arbitrary compatible profile and each $j\ne i$ we obtain
\begin{align*}
 &u_j^{G^{\rm A}}(h_\emptyset,\bs_i^{\rm A}(\theta_i),\bs_{-i}^{\rm A}(\theta_{-i}),\theta_j)\\
 &\qquad=\sum_{\ell=1}^{C_j^{\bar\theta-1}}\theta_{j\ell}
        -\sum_{\tau=0}^{\bar\theta-1}\tau c_j^\tau\\
 &\qquad=u_j^{G^{\rm A}}(h_\emptyset,s_i',\bs_{-i}^{\rm A}(\theta_{-i}),\theta_j).
\end{align*}
This verifies Definition~\ref{def:nonbossy}(ii). Thus $\bs^{\rm A}$ is non-bossy in payoffs and $(G^{\rm A},\bs^{\rm A})$ attains the lower bound established in Appendix~\ref{app:nboptimal}, proving Proposition~\ref{prop:nboptimal}.\hfill$\square$

\section{Proofs of Lemma~\ref{lem:sp-properties}, Proposition~\ref{prop-rev-SP}\texorpdfstring{, and Equation~\eqref{eq:no-feedback-sp} in Section~\ref{sec_osp}}{, and Equation (\ref{eq:no-feedback-sp}) in Section \ref{sec_osp}}}\label{app:sp}

\subsection{Proof of Lemma~\ref{lem:sp-properties}}\label{app:proof-lemma-sp}
\begin{proof}
The inclusion $\SP^N(G)\subseteq\SP^{N'}(G)$ for $N\leq N'$ follows
because a frame with at most $N$ cells also has at most $N'$ cells.
With a single cell, \eqref{def-fsp} reduces to \eqref{eq:osp}, giving $\SP^1(G)=\OSP(G)$.

We next verify the relation to ordinary dominant strategies. Suppose
first that $\bs\in\SP^N(G)$. Fix $i$, $\theta_i$, $s_i'$, and
$s_{-i}$. If the plays from $h_\emptyset$ under
$(\bs_i(\theta_i),s_{-i})$ and $(s_i',s_{-i})$ coincide, the resulting
payoffs are equal. Otherwise, let $h\in I_i$ be the history at which
these two plays first diverge. Both strategies reach $I_i$ and choose
different actions there, so $I_i\in\alpha(\bs_i(\theta_i),s_i')$.
The cell of a verifying frame that contains $(h,s_{-i})$ gives
\[
 u_i^G(h,\bs_i(\theta_i),s_{-i},\theta_i)
 \geq u_i^G(h,s_i',s_{-i},\theta_i).
\]
Both plays from the initial history reach $h$. Hence this is also the
required payoff comparison from $h_\emptyset$, proving
$\bs\in\SP(G)$.

Conversely, suppose that $\bs\in\SP(G)$, and fix $i$, $\theta_i$,
$s_i'$, $I_i\in\alpha(\bs_i(\theta_i),s_i')$, and
$(h,s_{-i})\in I_i\times S_{-i}^G$. Perfect recall implies that the
actions of agent $i$ recorded before $h$ agree with both
$\bs_i(\theta_i)$ and $s_i'$. Choose an opponents' strategy profile
$\sigma_{-i}$ that takes the actions recorded before $h$ and
agrees with $s_{-i}$ at every opponents' information set containing a
history that extends $h$. This is possible: by perfect recall, an
opponent's information set encountered before $h$ cannot also be
encountered after $h$. Complete the profile arbitrarily elsewhere.
The profiles $(\bs_i(\theta_i),\sigma_{-i})$ and
$(s_i',\sigma_{-i})$ both reach $h$, and their continuations there
are the same as under $s_{-i}$. Dominance at the initial history
therefore implies
\begin{equation}\label{eq:sp-pointwise-continuation}
 u_i^G(h,\bs_i(\theta_i),s_{-i},\theta_i)
 \geq u_i^G(h,s_i',s_{-i},\theta_i).
\end{equation}
By \eqref{eq:sp-pointwise-continuation}, the partition of $I_i\times S_{-i}^G$ into singletons
verifies the prescribed strategy against $s_i'$. Because $G$ is finite,
these partitions are finite. Thus $\SP^N(G)=\SP(G)$ whenever
\[
 N\geq\max\bigl(\{1\}\cup
 \{|I_i\times S_{-i}^G|:i\in\calN,\ I_i\in\calI_i\}\bigr).
\]
This formula also covers mechanisms with no decision nodes.

Finally, let $\bs\in\SP^N(G)$. Fix $i$, $\theta_i$, $s_i'$, and
$I_i\in\alpha(\bs_i(\theta_i),s_i')$ with
$\tilde{\Theta}_{-i}(I_i,\bs_{-i})\ne\varnothing$, and take a verifying
frame $\calT$ of $I_i\times S_{-i}^G$ with at most $N$ cells. For
each $\theta_{-i}\in\tilde{\Theta}_{-i}(I_i,\bs_{-i})$, perfect recall
implies that both $(\bs_i(\theta_i),\bs_{-i}(\theta_{-i}))$ and
$(s_i',\bs_{-i}(\theta_{-i}))$ reach the same history in $I_i$:
all strategies of agent $i$ that can reach $I_i$ choose the same
sequence of her preceding actions. Denote this history by
$h(\theta_{-i})$. For each $T\in\calT$, set
\[
 T^*=\{\theta_{-i}\in\tilde{\Theta}_{-i}(I_i,\bs_{-i}):
       (h(\theta_{-i}),\bs_{-i}(\theta_{-i}))\in T\}.
\]
The nonempty sets $T^*$ form a partition with at most $N$ cells.
The payoff from either strategy at the initial history equals its
continuation payoff at $h(\theta_{-i})$. Restricting the comparison
on $T$ to the displayed states therefore gives
\begin{align*}
 &\min_{\theta_{-i}\in T^*}
 u_i^G(h_\emptyset,\bs_i(\theta_i),\bs_{-i}(\theta_{-i}),\theta_i)\\
 &\hspace{12mm}\geq
 \max_{\theta_{-i}\in T^*}
 u_i^G(h_\emptyset,s_i',\bs_{-i}(\theta_{-i}),\theta_i).
\end{align*}
Thus $\bs\in\XP^N(G)$.
\end{proof}

\subsection{Proof of Proposition~\ref{prop-rev-SP}}\label{app:proof-prop-sp}
\begin{proof}
Suppose that $(G,\bs)$ $\SP^N$-implements $f$, and let
$(\widehat{G},\widehat{\bs})$ be given by Lemma~\ref{lem:pruning}. The mechanism
$\widehat{G}$ is finite, and outcome equivalence gives
\[
 f(\theta)=\widehat{g}\bigl(z^{\widehat{G}}(h_\emptyset,\widehat{\bs}(\theta))\bigr)
 \quad\text{for every }\theta\in\Theta.
\]
It remains to show that $\widehat{\bs}\in\SP^N(\widehat{G})$.

Fix $i$, $\theta_i$, $\widehat{s}_i'\in S_i^{\widehat{G}}$, and
$\widehat{I}_i=I_i\cap \widehat{H}\in\alpha(\widehat{\bs}_i(\theta_i),\widehat{s}_i')$.
Extend $\widehat{s}_i'$ to a strategy $s_i'\in S_i^G$ by
assigning its action at each retained information set $\widehat{I}_i$ to the
corresponding original information set $I_i$, and choosing any
admissible actions at information sets disjoint from $\widehat{H}$. Similarly,
let $E(\widehat{s}_{-i})\in S_{-i}^G$ denote the extension of each
$\widehat{s}_{-i}\in S_{-i}^{\widehat{G}}$ obtained by fixing one admissible
action at each information set disjoint from $\widehat{H}$. Distinct retained strategy
profiles have distinct extensions because their extensions agree
with them at every retained information set.

Since $\widehat{I}_i$ is reachable under $\widehat{\bs}_i(\theta_i)$, Lemma~\ref{lem:pruning}
implies $\theta_i\in\Phi_i(\widehat{I}_i)$. At every $\widehat{h}\in \widehat{I}_i$,
following the sincere strategy keeps $\theta_i$ in the revelation
process, regardless of the opponents' retained actions. Therefore
the original strategy $\bs_i(\theta_i)$ agrees with
$\widehat{\bs}_i(\theta_i)$ at all information sets reached from $\widehat{h}$
against an extended opponents' profile. All these continuations stay
in $\widehat{H}$. The same is true under $s_i'$ because it takes
retained actions at every retained information set. Consequently,
for every $(\widehat{h},\widehat{s}_{-i})\in \widehat{I}_i\times S_{-i}^{\widehat{G}}$,
\begin{align*}
 u_i^{\widehat{G}}(\widehat{h},\widehat{\bs}_i(\theta_i),\widehat{s}_{-i},\theta_i)
 &=u_i^G(\widehat{h},\bs_i(\theta_i),E(\widehat{s}_{-i}),\theta_i),\\
 u_i^{\widehat{G}}(\widehat{h},\widehat{s}_i',\widehat{s}_{-i},\theta_i)
 &=u_i^G(\widehat{h},s_i',E(\widehat{s}_{-i}),\theta_i).
\end{align*}
Extending the strategies witnessing reachability of $\widehat{I}_i$ in the
same way shows that $I_i\in\alpha(\bs_i(\theta_i),s_i')$:
the sincere and deviating strategies reach $I_i$ and prescribe
different actions there.

Because $\bs\in\SP^N(G)$, take a frame $\calT$ of
$I_i\times S_{-i}^G$ with at most $N$ cells such that, for every
$T\in\calT$,
\[
 \min_{(h,s_{-i})\in T}
 u_i^G(h,\bs_i(\theta_i),s_{-i},\theta_i)
 \geq
 \max_{(h,s_{-i})\in T}
 u_i^G(h,s_i',s_{-i},\theta_i).
\]
For each $T\in\calT$, define
\[
 \widehat{T}=\{(\widehat{h},\widehat{s}_{-i})\in \widehat{I}_i\times S_{-i}^{\widehat{G}}:
              (\widehat{h},E(\widehat{s}_{-i}))\in T\}.
\]
Discarding empty sets gives a frame $\widehat{\calT}$ of
$\widehat{I}_i\times S_{-i}^{\widehat{G}}$ with at most $N$ cells. Under the
identification of each $\widehat{s}_{-i}$ with $E(\widehat{s}_{-i})$, every $\widehat{T}$ is a subset of its original cell $T$.
The payoff equalities above therefore imply
\begin{align*}
 &\min_{(\widehat{h},\widehat{s}_{-i})\in \widehat{T}}
 u_i^{\widehat{G}}(\widehat{h},\widehat{\bs}_i(\theta_i),\widehat{s}_{-i},\theta_i)\\
 &\quad\geq
 \min_{(h,s_{-i})\in T}
 u_i^G(h,\bs_i(\theta_i),s_{-i},\theta_i)\\
 &\quad\geq
 \max_{(h,s_{-i})\in T}
 u_i^G(h,s_i',s_{-i},\theta_i)\\
 &\quad\geq
 \max_{(\widehat{h},\widehat{s}_{-i})\in \widehat{T}}
 u_i^{\widehat{G}}(\widehat{h},\widehat{s}_i',\widehat{s}_{-i},\theta_i).
\end{align*}
Thus $\widehat{\bs}\in\SP^N(\widehat{G})$, as required.
\end{proof}

\subsection{\texorpdfstring{Proof of Equation~\eqref{eq:no-feedback-sp} in Section~\ref{sec_osp}}{Proof of Equation (\ref{eq:no-feedback-sp}) in Section \ref{sec_osp}}}\label{app:no-feedback-sp}

\begin{proof}
Write $G=G^{\rm A^0}$ and $\bs=\bs^{\rm A^0}$. By Appendix~\ref{app:proof-no-feedback}, sincere bidding is a dominant strategy, so $\bs\in\SP(G)$ and $M^{\rm SP}(G,\bs)$ is well defined. Fix a bidder $i$, a type $\theta_i$, a deviation $s_i'$, and an earliest point of departure $I_i^t\in\alpha(\bs_i(\theta_i),s_i')$. Let $(y_i^p)_{p<t}$ be the own past bids of $i$ at $I_i^t$. For each personal state $(h,s_{-i})\in I_i^t\times S_{-i}^G$, we construct a profile of opponents' types $\theta'_{-i}(h,s_{-i})\in\tilde{\Theta}_{-i}(I_i^t,\bs_{-i})$ such that, for each $s_i\in\{\bs_i(\theta_i),s_i'\}$,
\begin{equation}\label{eq:nf-sp-state}
 u_i^G(h,s_i,s_{-i},\theta_i)
 =u_i^G\bigl(h_\emptyset,s_i,\bs_{-i}(\theta'_{-i}(h,s_{-i})),\theta_i\bigr).
\end{equation}

To construct this profile, fix $(h,s_{-i})\in I_i^t\times S_{-i}^G$. The history $h$ records the bids of every bidder in the rounds $p<t$ and the round-$t$ bids of the bidders $j<i$. For each $j\ne i$, define a demand schedule $(y_j^p)_{p=0}^{T}$ as follows. For every round $p$ in which $h$ records a bid of $j$, let $y_j^p$ be that bid. For the remaining rounds $p<T$, in increasing order, let
\[
 y_j^p=s_j(I_j^p),
\]
where $I_j^p$ is the information set of $j$ in round $p$ with own past bids $(y_j^0,\ldots,y_j^{p-1})$. Finally, let $y_j^T=0$. The schedule is nonincreasing. As in Step~1 of Appendix~\ref{app:proof-no-feedback}, define $\theta_j'\in\Theta_j$ by
\[
 \theta'_{j\ell}=\min\{p\in\{0,\ldots,T\}:y_j^p<\ell\},
 \qquad \ell=1,\ldots,L,
\]
so that $Q(p;\theta_j')=y_j^p$ for every $p\in\{0,\ldots,T\}$. Let $\theta'_{-i}(h,s_{-i})=(\theta_j')_{j\ne i}$.

Now fix $s_i\in\{\bs_i(\theta_i),s_i'\}$ and consider the strategy profile $(s_i,\bs_{-i}(\theta'_{-i}(h,s_{-i})))$. Since $I_i^t\in\alpha(\bs_i(\theta_i),s_i')$, perfect recall implies that $s_i$ bids $y_i^p$ in every round $p<t$ reached. Each opponent $j$ bids $\min\{y_j^{p-1},Q(p;\theta_j')\}=y_j^p$ in every round $p$ reached. By induction on $p<t$, the bids in round $p$ are those recorded in $h$, and the clock continues after round $p$ because it does so in $h$. In round $t$, the bidders $j<i$ bid $y_j^t$, as recorded in $h$. Hence
\[
 h\prec z^G\bigl(h_\emptyset,s_i,\bs_{-i}(\theta'_{-i}(h,s_{-i}))\bigr)
 \qquad\text{and}\qquad
 \theta'_{-i}(h,s_{-i})\in\tilde{\Theta}_{-i}(I_i^t,\bs_{-i}).
\]

Next, starting at $h$, compare the strategy profiles $(s_i,s_{-i})$ and $(s_i,\bs_{-i}(\theta'_{-i}(h,s_{-i})))$. In every round $p\ge t$ reached, each opponent $j$ whose round-$p$ bid is not recorded in $h$ bids $y_j^p$ under both profiles: under $s_j$ by the definition of the schedule, and under $\bs_j(\theta_j')$ because $\min\{y_j^{p-1},Q(p;\theta_j')\}=y_j^p$. Bidder $i$'s information sets depend only on her own past bids, so by induction on $p$ she also makes the same bids under both profiles. Therefore
\[
 z^G(h,s_i,s_{-i})
 =z^G\bigl(h,s_i,\bs_{-i}(\theta'_{-i}(h,s_{-i}))\bigr)
 =z^G\bigl(h_\emptyset,s_i,\bs_{-i}(\theta'_{-i}(h,s_{-i}))\bigr),
\]
which gives \eqref{eq:nf-sp-state}.

Since $\theta'_{-i}(h,s_{-i})\in\tilde{\Theta}_{-i}(I_i^t,\bs_{-i})$ for every personal state $(h,s_{-i})$, we have $\tilde{\Theta}_{-i}(I_i^t,\bs_{-i})\ne\varnothing$. By Definition~\ref{def:n-framing} and \eqref{eq:complexity}, there is a frame $\calT$ of $\tilde{\Theta}_{-i}(I_i^t,\bs_{-i})$ with $|\calT|\le M^{\rm XP}(G,\bs)$ that satisfies \eqref{eq:framing}. For each $T\in\calT$, let
\[
 T^*=\{(h,s_{-i})\in I_i^{t}\times S_{-i}^G:\theta'_{-i}(h,s_{-i})\in T\}.
\]
The nonempty sets $T^*$ form a frame of $I_i^t\times S_{-i}^G$ with at most $|\calT|$ cells. For each of them, \eqref{eq:nf-sp-state} and \eqref{eq:framing} give
\begin{align*}
 \min_{(h,s_{-i})\in T^*}u_i^G(h,\bs_i(\theta_i),s_{-i},\theta_i)
 &\ge\min_{\theta_{-i}\in T}
   u_i^G(h_\emptyset,\bs_i(\theta_i),\bs_{-i}(\theta_{-i}),\theta_i)\\
 &\ge\max_{\theta_{-i}\in T}
   u_i^G(h_\emptyset,s_i',\bs_{-i}(\theta_{-i}),\theta_i)\\
 &\ge\max_{(h,s_{-i})\in T^*}u_i^G(h,s_i',s_{-i},\theta_i),
\end{align*}
which is \eqref{def-fsp}. Since $i$, $\theta_i$, $s_i'$, and $I_i^t$ were arbitrary, $\bs\in\SP^N(G)$ for $N=M^{\rm XP}(G,\bs)$. Hence $M^{\rm SP}(G,\bs)\le M^{\rm XP}(G,\bs)$. The reverse inequality is \eqref{eq:xp-sp-comparison}, and Lemma~\ref{prop:ausubel-no-feedback} gives the common value.
\end{proof}


\begin{thebibliography}{99}
\addcontentsline{toc}{section}{\refname}



\bibitem[Ashlagi and Gonczarowski(2018)]{AshlagiGonczarowski2018}
Ashlagi, Itai and Yannai A. Gonczarowski (2018), ``Stable matching mechanisms are not obviously strategy-proof.'' \emph{Journal of Economic Theory}, 177, 405--425.
\url{https://doi.org/10.1016/j.jet.2018.07.001}.

\bibitem[Ausubel(2004)]{Ausubel2004}
Ausubel, Lawrence M. (2004), ``An efficient ascending-bid auction for multiple objects.'' \emph{American Economic Review}, 94(5), 1452--1475.
\url{https://doi.org/10.1257/0002828043052330}.

\bibitem[Ausubel(2018)]{Ausubel2018}
Ausubel, Lawrence M. (2018), ``An efficient ascending-bid auction for multiple objects: Reply.'' \emph{American Economic Review}, 108(2), 561--563.
\url{https://doi.org/10.1257/aer.20171408}.

\bibitem[Ausubel and Cramton(2004)]{AusubelCramton2004}
Ausubel, Lawrence M. and Peter Cramton (2004), ``Auctioning many divisible goods.'' \emph{Journal of the European Economic Association}, 2(2--3), 480--493.
\url{https://doi.org/10.1162/154247604323068168}.

\bibitem[Bade and Gonczarowski(2017)]{BadeGonczarowski2017}
Bade, Sophie and Yannai A. Gonczarowski (2017), ``Gibbard--Satterthwaite success stories and obvious strategyproofness.'' Working paper, arXiv:1610.04873, version 3, March 18. Extended abstract in \emph{Proceedings of the 2017 ACM Conference on Economics and Computation}, 565.
\url{https://arxiv.org/abs/1610.04873v3}.

\bibitem[Engelmann and Grimm(2009)]{EngelmannGrimm2009}
Engelmann, Dirk and Veronika Grimm (2009), ``Bidding behaviour in multi-unit auctions---an experimental investigation.'' \emph{The Economic Journal}, 119(537), 855--882.
\url{https://doi.org/10.1111/j.1468-0297.2009.02249.x}.

\bibitem[Gonczarowski, Heffetz, and Thomas(2026)]{GonczarowskiHeffetzThomas2026}
Gonczarowski, Yannai A., Ori Heffetz, and Clayton Thomas (2026), ``Strategyproofness-exposing descriptions of matching mechanisms.'' Working paper, arXiv:2209.13148, version 4, September 9.
\url{https://doi.org/10.48550/arXiv.2209.13148}.

\bibitem[Gonczarowski, Heffetz, Ishai, and Thomas(2024)]{GonczarowskiEtAl2024}
Gonczarowski, Yannai A., Ori Heffetz, Guy Ishai, and Clayton Thomas (2024), ``Describing deferred acceptance and strategyproofness to participants: Experimental analysis.'' Working paper, arXiv:2409.18166.
\url{https://doi.org/10.48550/arXiv.2409.18166}.

\bibitem[Kagel and Levin(2001)]{KagelLevin2001}
Kagel, John H. and Dan Levin (2001), ``Behavior in multi-unit demand auctions: Experiments with uniform price and dynamic Vickrey auctions.'' \emph{Econometrica}, 69(2), 413--454.
\url{https://doi.org/10.1111/1468-0262.00197}.

\bibitem[Kagel and Levin(2009)]{KagelLevin2009}
Kagel, John H. and Dan Levin (2009), ``Implementing efficient multi-object auction institutions: An experimental study of the performance of boundedly rational agents.'' \emph{Games and Economic Behavior}, 66(1), 221--237.
\url{https://doi.org/10.1016/j.geb.2008.06.002}.

\bibitem[Katu\v{s}\v{c}\'{a}k and Kittsteiner(2025)]{KatuscakKittsteiner2025}
Katu\v{s}\v{c}\'{a}k, Peter and Thomas Kittsteiner (2025), ``Strategy-proofness made simpler.'' \emph{Management Science}, 71(9), 7560--7578.
\url{https://doi.org/10.1287/mnsc.2023.02531}.

\bibitem[Li(2017a)]{Li2017OXP}
Li, Shengwu (2017a), ``Obvious ex post equilibrium.'' \emph{American Economic Review}, 107(5), 230--234.
\url{https://doi.org/10.1257/aer.p20171029}.

\bibitem[Li(2017b)]{Li2017OSP}
Li, Shengwu (2017b), ``Obviously strategy-proof mechanisms.'' \emph{American Economic Review}, 107(11), 3257--3287.
\url{https://doi.org/10.1257/aer.20160425}.

\bibitem[Mackenzie(2020)]{Mackenzie2020}
Mackenzie, Andrew (2020), ``A revelation principle for obviously strategy-proof implementation.'' \emph{Games and Economic Behavior}, 124, 512--533.
\url{https://doi.org/10.1016/j.geb.2020.09.010}.

\bibitem[Manelli et~al.(2006)Manelli, Sefton, and Wilner]{ManelliEtAl2006}
Manelli, Alejandro M., Martin Sefton, and Benjamin S. Wilner (2006), ``Multi-unit auctions: A comparison of static and dynamic mechanisms.'' \emph{Journal of Economic Behavior \& Organization}, 61(2), 304--323.
\url{https://doi.org/10.1016/j.jebo.2005.04.014}.

\bibitem[Masuda et~al.(2022)Masuda, Mikami, Sakai, Serizawa, and Wakayama]{MasudaEtAl2022}
Masuda, Takehito, Ryo Mikami, Toyotaka Sakai, Shigehiro Serizawa, and Takuma Wakayama (2022), ``The net effect of advice on strategy-proof mechanisms: An experiment for the Vickrey auction.'' \emph{Experimental Economics}, 25(3), 902--941.
\url{https://doi.org/10.1007/s10683-021-09736-5}.

\bibitem[Nagel and Saitto(2026a)]{NagelSaitto2026}
Nagel, Lea and Roberto Saitto (2026a), ``A measure of complexity for strategy-proof mechanisms.'' \emph{Econometrica}, forthcoming. Manuscript dated August 4, 2026.
\url{https://sites.google.com/view/roberto-saitto/research}.

\bibitem[Nagel and Saitto(2026b)]{NagelSaittoTransparency2026}
Nagel, Lea and Roberto Saitto (2026b), ``Designing simpler mechanisms: Transparency and as-if dominance.'' Working paper, April 27. Previously circulated as ``As-if dominant strategy mechanisms.''
\url{https://www.roberto-saitto.com/research}.

\bibitem[Okamoto(2018)]{Okamoto2018}
Okamoto, Noriaki (2018), ``An efficient ascending-bid auction for multiple objects: Comment.'' \emph{American Economic Review}, 108(2), 555--560.
\url{https://doi.org/10.1257/aer.20160970}.

\bibitem[Osborne and Rubinstein(1994)]{OsborneRubinstein1994}
Osborne, Martin J. and Ariel Rubinstein (1994), \emph{A Course in Game Theory}. MIT Press, Cambridge, Massachusetts.
\url{https://mitpress.mit.edu/9780262150415/a-course-in-game-theory/}.

\bibitem[Pycia and Troyan(2023)]{PyciaTroyan2023}
Pycia, Marek and Peter Troyan (2023), ``A theory of simplicity in games and mechanism design.'' \emph{Econometrica}, 91(4), 1495--1526.
\url{https://doi.org/10.3982/ECTA16310}.

\bibitem[Vickrey(1961)]{Vickrey1961}
Vickrey, William (1961), ``Counterspeculation, auctions, and competitive sealed tenders.'' \emph{The Journal of Finance}, 16(1), 8--37.
\url{https://doi.org/10.1111/j.1540-6261.1961.tb02789.x}.

\bibitem[Zhang and Levin(2021)]{ZhangLevin2021}
Zhang, Luyao and Dan Levin (2021), ``Partition obvious preference and mechanism design: Theory and experiment.'' Working paper, June 20 version, SSRN 2927190.
\url{https://doi.org/10.2139/ssrn.2927190}.


\end{thebibliography}
\end{document}